%% file: 0_main.tex
\documentclass[final,5p,times,twocolumn,authoryear]{elsarticle}

\usepackage{amssymb}
\usepackage{amsmath}

\usepackage{xcolor}
\usepackage{soul}
\usepackage{tabularx}

\journal{ISPRS Journal of Photogrammetry and Remote Sensing}

\begin{document}

\begin{frontmatter}



\title{A physically motivated layered-interface model for mapping alpine snowpack stratigraphy using SAR tomography} 

\author[a]{Luca Mantuano\corref{cor1}}
\ead{luca.mantuano@polimi.it}

\author[a]{Pietro Grassi}
\author[a]{Naomi Petrushevsky}
\author[a]{Marco Manzoni}
\author[b]{Martina Lodigiani}
\author[b,c]{Paolo Perret}
\author[b]{Fabrizio Troilo}
\author[b,d]{Pietro Di Sopra}
\author[c]{Sofia Rustioni}
\author[c]{Lorenzo Silvestri}
\author[c]{Marco Pasian}
\author[a]{Stefano Tebaldini}

\cortext[cor1]{Corresponding author.}
\affiliation[a]{organization={Radar Imaging and Digital Earth (RIDE) Laboratory, Department of Electronics, Information and Bioengineering, Politecnico di Milano},
            city={Milano},
            country={Italy}}
            
\affiliation[b]{organization={Fondazione Montagna sicura - Montagne Sûre},
            city={Courmayeur},
            country={Italy}}
            
\affiliation[c]{organization={University of Pavia, Dept. of Electrical, Computer Science and Biomedical Engineering},
            city={Pavia},
            country={Italy}}

\affiliation[d]{organization={University of Pavia, Dept. of Earth and Environmental Sciences},
            city={Pavia},
            country={Italy}}

\input{Abstract}


\end{frontmatter}


\renewcommand{\arraystretch}{1.2}

\input{1_Introduction}

\input{2_Campaign}

\input{3_Processing}

\input{4_ModelAndInversion}

\input{5_DerivationAndInterpretation}

\input{6_Results}

\input{7_DiscussionAndConclusion}

\section*{Funding}
This study was partly carried out within the Space It Up program and received funding from the ASI and the MUR – Contract n. 2024-5-E.0 - CUP n. I53D24000060005. This manuscript reflects the views and opinions of the authors only; the funding bodies cannot be held responsible for them.

\renewcommand{\arraystretch}{1}

\bibliographystyle{elsarticle-harv}
\bibliography{Bibliography}

\end{document}

%% file: Abstract.tex
\begin{abstract}

Characterising the internal structure of seasonal snow over spatially distributed areas remains challenging, as conventional stratigraphic measurements are limited to individual locations. Previous ground-based SAR tomography experiments have demonstrated the ability to resolve internal snowpack interfaces using multi-gigahertz bandwidths, which are incompatible with airborne and spaceborne X-band SAR systems. This study introduces a physically motivated scattering model that represents the snowpack as a limited number of locally parallel scattering interfaces. By incorporating this prior information into a sparse inversion framework, the proposed approach enables super-resolution tomographic reconstruction despite the limited bandwidth and tomographic aperture. The method was tested using X-band UAV SAR data acquired with a bandwidth of only 400 MHz during an experimental campaign in the Italian Alps and validated against independent snowpit observations and ground-based radar measurements. The results demonstrate the capability to reconstruct spatially continuous maps of internal snowpack interfaces with a spatial resolution of approximately $5\times5$~m. The reconstructed stratigraphy shows close agreement with independently observed transitions in snow morphology and dielectric properties. The main limitation concerns the weak radar response from the air-snow interface under dry-snow conditions, resulting in snow-depth estimation errors of approximately 15 cm when this interface was not detected and below 5 cm when it was successfully retrieved. Overall, these findings demonstrate the potential of physically motivated sparse tomography for mapping internal snowpack stratigraphy using bandwidths compatible with airborne and spaceborne SAR systems.

\end{abstract}

%% file: 1_Introduction.tex
\section{Introduction}
\label{Introduction}

Seasonal snow is among the most dynamic components of the Earth's cryosphere. Acting as a natural reservoir, the snowpack accumulates frozen precipitation during winter months and releases meltwater in spring and early summer, sustaining river discharge, groundwater recharge, and agricultural irrigation across large portions of the globe \citep{immerzeel_importance_2020,viviroli_mountains_2007}. In addition to its direct hydrological role, the snowpack exerts a profound influence on the Earth's energy balance through its high albedo, modulating surface-temperature feedbacks and land-atmosphere interactions at regional and global scales \citep{flanner_radiative_2011}. Snow-cover extent is therefore recognised as an Essential Climate Variable by the Global Climate Observing System, and its accurate characterisation is a prerequisite for reliable water-resource management, flood forecasting, hydropower planning, avalanche-hazard assessment, and ecological modelling \citep{gcos_ecv_2022}.

The accurate retrieval of key snowpack variables, including snow depth, snow water equivalent (SWE), density profiles, and internal stratigraphy, is central to improving our understanding of the present state of the cryosphere \citep{intergovernmental_panel_on_climate_change_ipcc_ocean_2022,miller_assessing_2022}. While snow depth and SWE are the parameters most directly relevant to hydrological modelling, the internal structure of the snowpack carries critical information about its metamorphic history, mechanical stability, and electromagnetic scattering behaviour \citep{schweizer_snow_2003,rutter_impact_2016}.

Snowpack stratigraphy measurements are generally obtained by performing snowpit analysis, which is point-scale and labour-intensive, as well as being difficult to carry out in remote or hazardous terrains. Other methods include the use of ground penetrating radars (GPRs) \citep{marshall_fmcw_2008,griessinger_measuring_2018}, which extend these measurements along transects, but remain limited in spatial coverage and operational flexibility.

Remote sensing is therefore indispensable for mapping snowpack properties at the spatial and temporal scales required by hydrological and climate applications.

Optical remote sensing provides the most widely used snow products by exploiting the high reflectance of snow in the visible and near-infrared spectrum. Sensors such as MODIS, Landsat, and Sentinel-2 have enabled global and frequent snow-cover mapping for more than two decades \citep{hall_accuracy_2007,dietz_european_2012,liang_fractional_2017}. However, optical observations require cloud-free conditions and provide no direct information on snow depth, density, or internal structure. LiDAR has emerged as one of the most accurate methods for snow-depth mapping. Airborne systems such as the Airborne Snow Observatory have demonstrated centimetre-level accuracy over large domains \citep{painter_airborne_2016}, while UAV-borne LiDAR has increased operational flexibility at the local scale \citep{harder_improving_2020}. Nevertheless, airborne LiDAR campaigns remain costly, geographically constrained, and logistically demanding \citep{ferraz_fusion_2018}.

Passive microwave radiometry has provided multi-decadal global SWE and snow-depth records from sensors such as SSM/I, AMSR-E, and AMSR2, exploiting the sensitivity of microwave brightness temperature to snow-grain scattering \citep{chang_nimbus-7_1987,chang_snow_1997,kelly_prototype_2003}. Its primary advantages are global coverage and all-weather operation, but retrievals are limited by coarse spatial resolution and degraded accuracy beneath dense forest canopies and in wet or melting snow \citep{tedesco_new_2016,takala_estimating_2011,pulliainen_patterns_2020}.

Synthetic aperture radar (SAR) provides an alternative that combines all-weather capabilities with high spatial resolution from spaceborne and airborne platforms. SAR signals at different frequencies interact with the snowpack in distinct ways, enabling multi-frequency observations to target different snow properties \citep{ulaby_snowcover_1984,kendra_radar_1998,dozier_estimation_2000,dozier_estimation_2000-1}. At X- and Ku-band, the signal is sensitive to volume scattering from snow grains and to dielectric contrasts at internal interfaces, making these frequencies of particular interest for characterising dry, cold snowpacks. C-band sensors have shown promise for snow-depth retrieval in deep snowpacks through intensity-based change detection \citep{lievens_snow_2019,lievens_sentinel-1_2022}, although uncertainties remain for shallow snow, wet-snow conditions, and dense vegetation \citep{brangers_tower-based_2024}. At longer wavelengths, such as L- and P-band, the signal penetrates more deeply and is sensitive to the snow-ground interface, enabling interferometric SWE retrieval through differential phase accumulation \citep{guneriussen_insar_2001,leinss_snow_2015,rott_penetration_2021}.
\begin{figure}
    \centering
    \includegraphics[width=\linewidth]{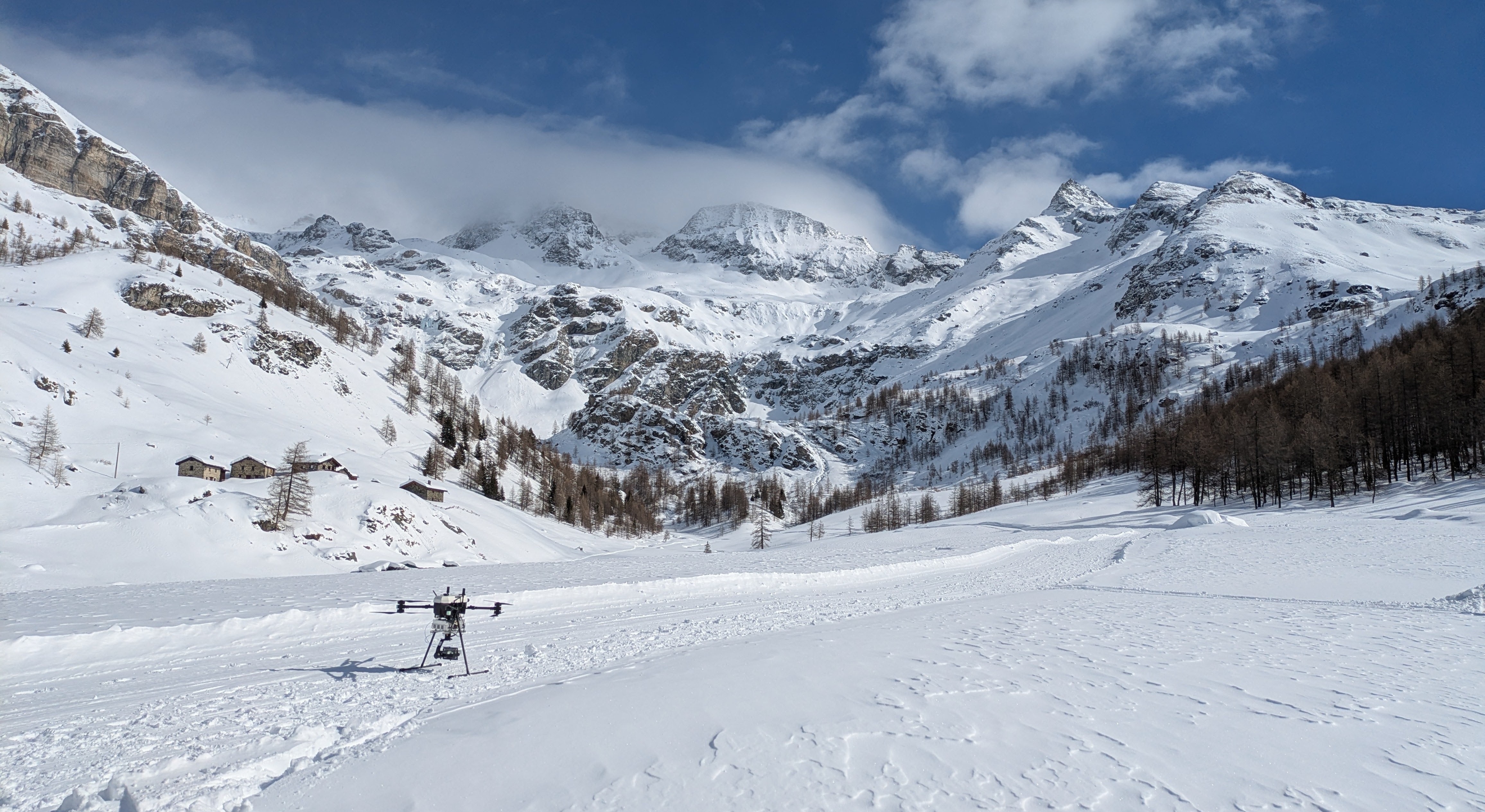}
    \caption{Overview of the study area at Cheneil during the February 2026 campaign.}
    \label{fig:PhotoScene}
\end{figure}

Nevertheless, a critical observational gap persists. The spatially distributed characterization of internal snowpack stratigraphy remains challenging. Most established remote sensing products provide either surface properties or measurements derived from the integrated electromagnetic response of the snowpack, rather than directly resolving its internal layering.

SAR tomography (TomoSAR) enables three-dimensional imaging through the coherent processing of multi-baseline acquisitions. Originally developed for urban and forest applications \citep{reigber2000,tebaldini_multibaseline_2012,zhu_demonstration_2012}, TomoSAR has progressively been extended to cryospheric targets \citep{tebaldini_imaging_2016,banda_single_2016}.

In snow applications, the retrieved vertical reflectivity profile is related to electromagnetic contrasts at the air-snow surface, internal layer interfaces, and the snow-ground boundary. Ground-based experiments, including the ESA AlpSAR and SnowScat campaigns, have demonstrated internal snowpack imaging at X- and Ku-band \citep{tebaldini_high_2013}, the observation of seasonal structural evolution \citep{frey_tomographic_2018}, and the retrieval of snowpack permittivity profiles \citep{rekioua_permittivity_2017}. In these experiments, the characterization of the snow internal stratigraphy is possible due to signal bandwidths of several GHz, which translate to exceptional vertical resolutions. Such bandwidths are not suitable for UAV or airborne implementations.

More recently, \citet{qiao_snow_2023} investigated the potential of Ku-band UAV TomoSAR for snowpack imaging, providing an early demonstration of UAV-based tomographic acquisitions over snow-covered terrain. However, their reconstruction relied on conventional tomographic imaging techniques, without explicitly accounting for the layered structure of the snowpack.

Compared with the wide bandwidths employed in ground-based experiments, the more limited bandwidth available to UAV-borne SAR systems reduces range resolution, making closely spaced snowpack interfaces more difficult to distinguish. Nevertheless, high-resolution ground-based experiments have shown that significant scattering contributions can originate from dielectric contrasts at internal snow-layer interfaces \citep{tebaldini_high_2013,frey_tomographic_2018}. This observation suggests that the internal radar response of the snowpack can be represented by a limited number of dominant scattering interfaces.

Building on this physical interpretation, the present work aims to estimate snow depth and reconstruct the internal structure of an Alpine snowpack using an X-band UAV TomoSAR system. To do so, the proposed approach explicitly incorporates the layered nature of the snowpack by representing its radar response through a limited number of scattering interfaces locally parallel to the terrain. These interfaces are associated with changes in snow grain morphology or dielectric properties between adjacent snow layers, as well as with the air-snow and snow-ground boundaries. By exploiting this physically motivated sparse representation, the proposed inversion provides super-resolution capabilities, enabling the identification of snowpack interfaces at separations below the nominal tomographic resolution, even under limited bandwidth conditions.

An experimental campaign was conducted in February 2026 in Cheneil, in the Italian Alps, to evaluate the proposed approach. The UAV TomoSAR system was deployed by Politecnico di Milano, while Fondazione Montagna Sicura (FMS) and the University of Pavia (UniPV) provided independent in situ measurements. FMS performed manual snowpit analyses, providing reference measurements of snow depth, density, grain size, grain type, and stratigraphic layering.
UniPV conducted ground-based radar measurements to provide a direct comparison with a different microwave sensing approach. The system, named SNOWAVE, employs a dual-receiver radar architecture capable of providing independent estimates of snowpack depth, stratigraphy, and density by jointly determining the wave propagation velocity within the snowpack and the positions of the reflected echoes \citep{pasian_snowpack_2019,pasian_experimental_2020,espin-lopez_proof--concept_2022,lodigiani_monitoring_2025}.

To the best of our knowledge, this is the first TomoSAR study to incorporate an explicit sparse layered-interface model in the inversion and to validate the retrieved internal interfaces against snowpit stratigraphy.

The remainder of this paper is organised as follows. Section 2 describes the study area, the UAV SAR acquisition, and the snowpit and SNOWAVE measurements. Section 3 presents SAR focusing, phase calibration, and conventional tomographic processing. Section 4 introduces the multi-layer snowpack model and its inversion, while Section 5 describes the derivation and interpretation of the snow products. Section 6 presents the experimental results and their validation against in situ observations. Finally, Section 7 discusses the main findings, their limitations and implications, and summarises the conclusions and future perspectives.

%% file: 2_Campaign.tex
\section{The Cheneil campaign}
\label{sec:data_acquisition}

\begin{figure}[t!]
    \centering
    \includegraphics[width=\linewidth]{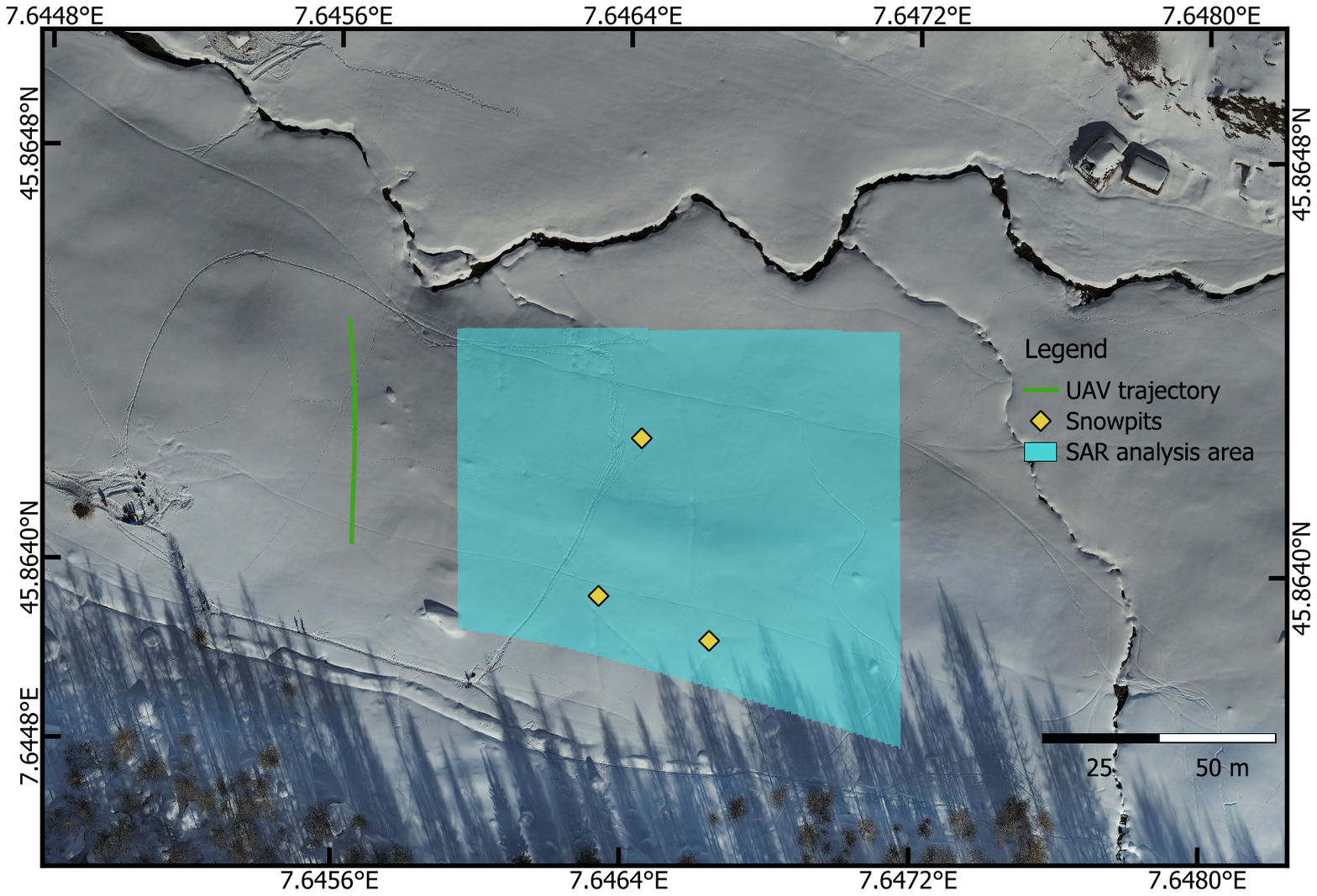}
    \caption{Overview of the Cheneil study area during the February 2026 campaign. Yellow markers indicate the snowpit locations. The green line shows the ground projection of the UAV flight trajectory, while the light-blue area delineates the SAR coverage with sufficient angular diversity for tomographic processing.}
    \label{fig:SceneMap}
\end{figure}

The experimental campaign was conducted during the morning of 18 February 2026 in the Cheneil settlement, in the Italian Alps (Valle d'Aosta, Italy). Cheneil is located at $45.8643^\circ$~N, $7.6437^\circ$~E, at an elevation of approximately 2100~m a.s.l. The SAR survey covered a relatively level snow-covered area immediately east of the settlement, with terrain slopes below 5° across most of the imaged area. This local low-relief area lies within a small Alpine basin bordered by steeper mountain slopes \citep{rava_geoportal}. Fig. \ref{fig:PhotoScene} provides an overview of the study area, while Fig. \ref{fig:SceneMap} shows the orthophoto of the scene, as well as the locations where snowpit and SNOWAVE measurements were performed.

Light snowfall was observed during the early morning, followed by increasingly broad clear spells towards midday. These observations are consistent with the regional meteorological bulletin issued on 18 February 2026, which reported residual weak precipitation, with snowfall above 1200-1300~m, followed by progressively wider clearings \citep{rava_geoportal}.

The experimental campaign was organised as follows: first the UAV system was flown over the undisturbed snowpack, and then the snowpits and SNOWAVE measurements were carried out.

\begin{figure}[t!]
    \centering
    \includegraphics[width=\linewidth]{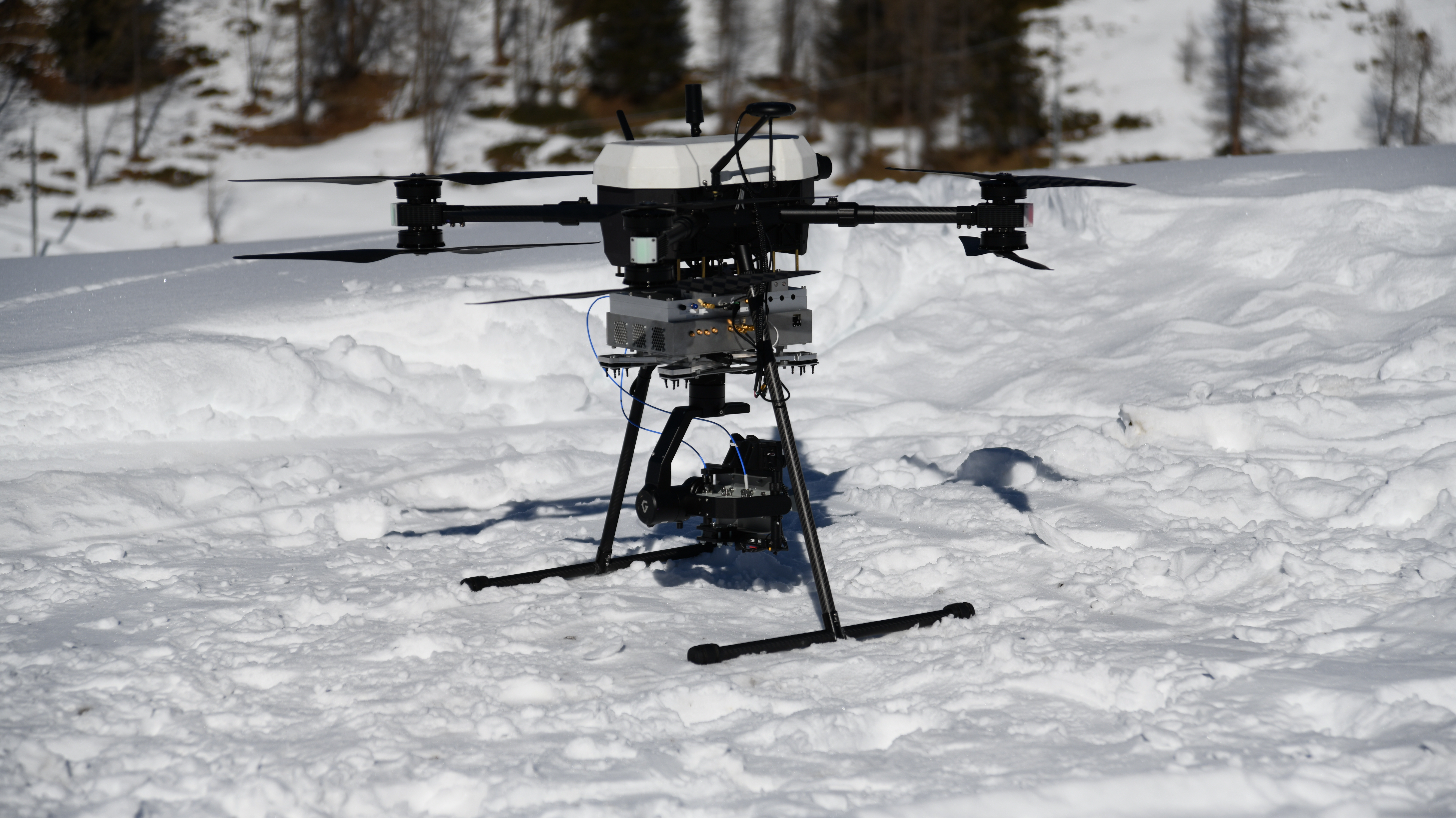}
    \caption{UAV SAR platform used for the X-band tomographic acquisition.}
    \label{fig:UAVplatform}
\end{figure}

\subsection{SAR acquisitions}
\label{sec:sar_acquisitions}

The SAR data were acquired with an X-band frequency-modulated continuous-wave radar developed as a prototype by Aresys and operated in VV polarisation. The system transmitted a linearly modulated chirp with a carrier frequency of $10$~GHz, a bandwidth of $400$~MHz, and a pulse repetition frequency (PRF) of $1$~kHz. The UAV platform, shown in Fig.~\ref{fig:UAVplatform}, was operated by Politecnico di Milano and was based on an AntX T-Drones MX860 octocopter, modified to support the campaign-specific needs. In this configuration, the platform could carry up to $10$~kg and had an approximate flight endurance of $20$ minutes. 

The radar front end comprised two horn antennas, one for transmission and one for reception, mounted on a gimbal to maintain stable pointing during acquisition. 

The UAV platform was equipped with an inertial navigation system, a gyroscope, a compass, and two GNSS antennas. A real-time kinematic (RTK) base station and post-processed kinematic (PPK) processing were used to improve the navigation solution. The resulting trajectory, available at $10$~Hz, was interpolated to the radar sampling times at a PRF of $1$~kHz.

The acquisition was conducted in stripmap mode. The UAV flew back and forth at a nominal speed of $5$~m/s along an approximately $60$-m trajectory, completing $30$ passes: $15$ from north to south (NS) and $15$ from south to north (SN). The nominal altitude of the first pass was $50$~m, and successive passes were vertically displaced by $0.10$~m, resulting in nominal altitudes ranging from $50.0$ to $52.9$~m. The antennas were pointed at a nominal off-nadir angle of $35^\circ$, with an angular aperture of approximately $\pm20^\circ$.

\begin{figure}[t!]
    \centering
    \includegraphics[width=\linewidth]{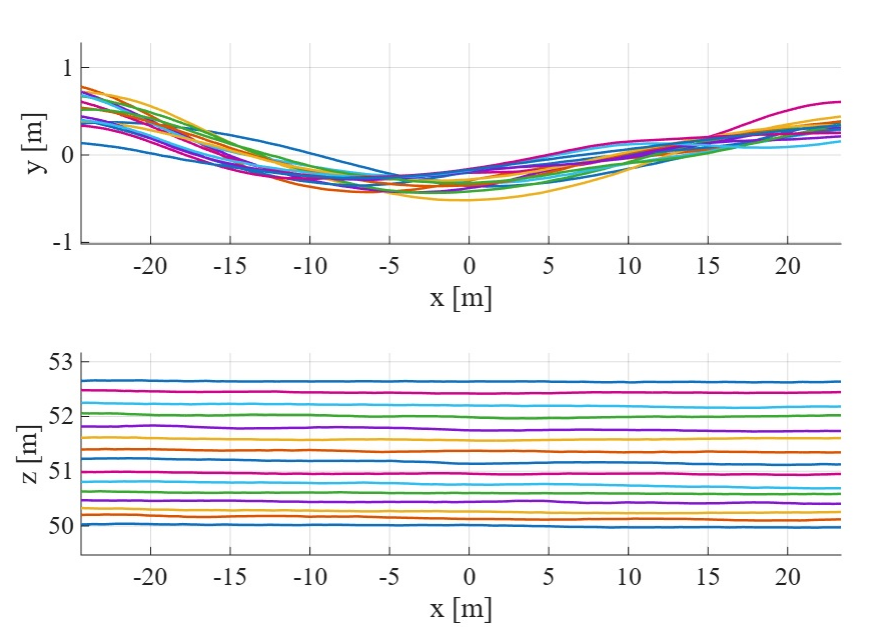}
    \caption{NS subset trajectories. (top) projection in the $(x,y)$ plane, showing the sinusoidal drift, (bottom) projection in the $(x,z)$ plane, showing the vertical baselines.}
    \label{fig:trajectories}
\end{figure}

The post-processed trajectories revealed a systematic, approximately sinusoidal horizontal drift, with opposite patterns for the NS and SN flight directions. The drift was likely caused by the combined effects of wind and payload imbalance. Because the two flight directions followed distinct trajectory families, the dataset was divided into two subsets of 15 passes. The analysis presented below uses the NS subset (Fig. \ref{fig:trajectories}) to maintain a consistent acquisition geometry across the tomographic stack.

\begin{figure}[t!]
    \centering
    \includegraphics[width=\linewidth]{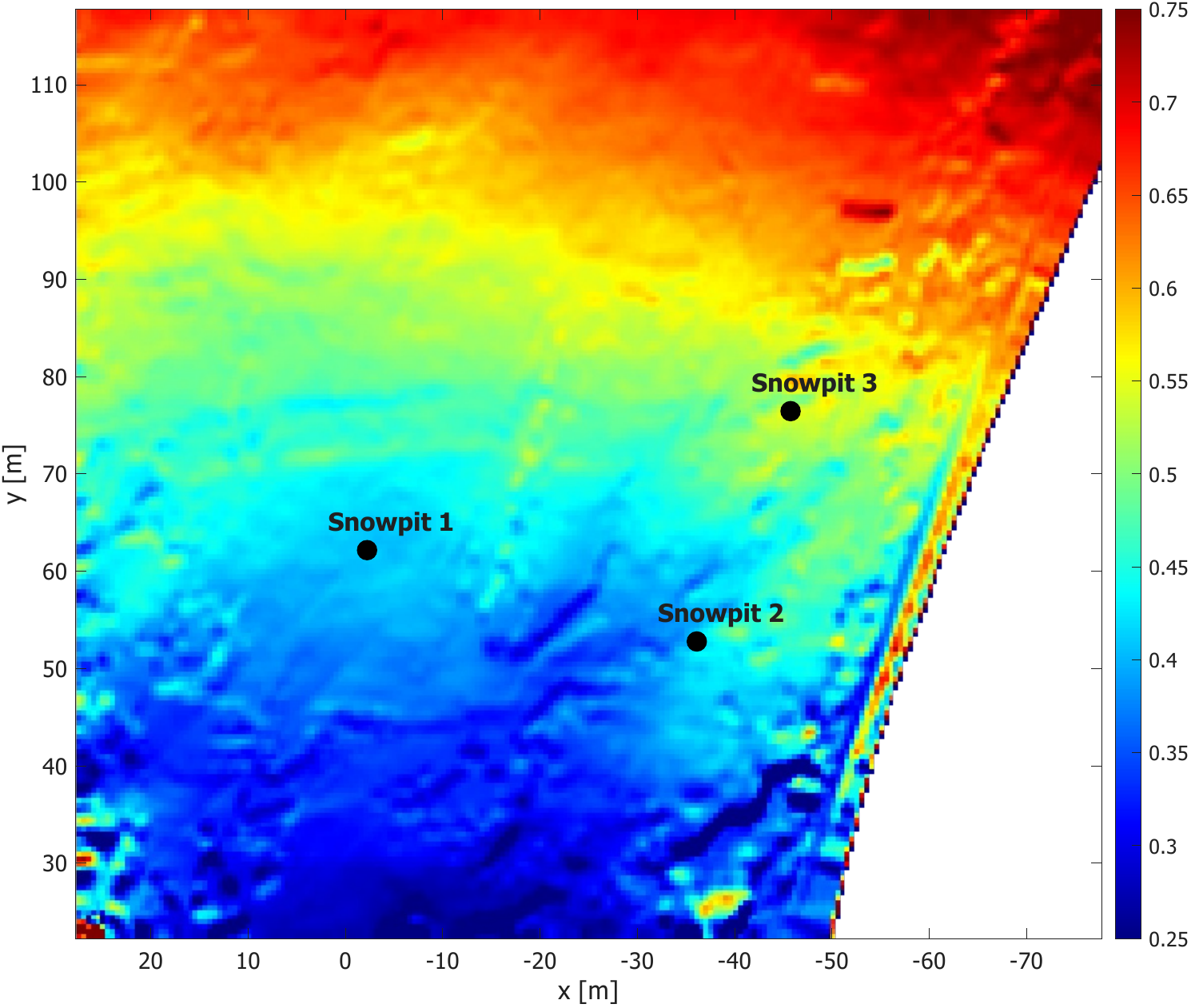}
    \caption{Nominal vertical resolution (values in meters).}
    \label{fig:rhoZ}
\end{figure}

For the NS subset, the nominal Fourier vertical resolution is shown in Fig. \ref{fig:rhoZ}. Due to the range-dependent acquisition geometry, it varies across the scene from approximately 0.30 m in near range to 0.75 m in far range.

\subsection{Snowpit observations}
\label{sec:snowpits}

\begin{figure*}[t!]
    \centering
    \includegraphics[width=0.33\linewidth]{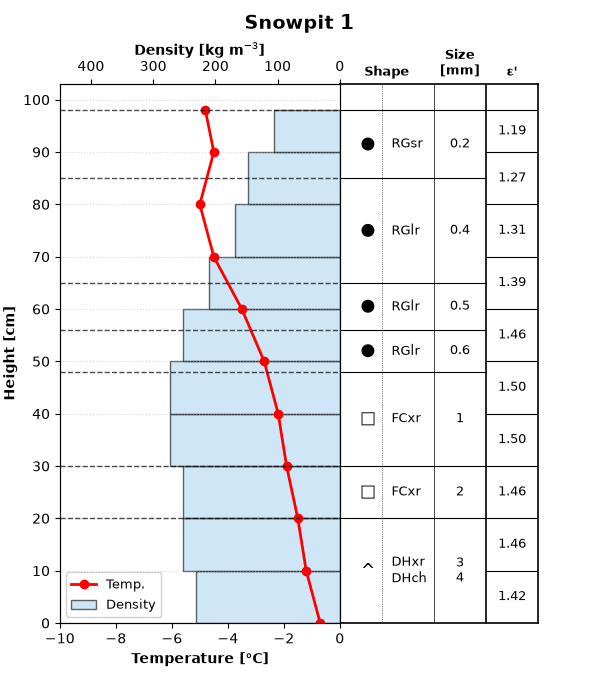}
    \includegraphics[width=0.33\linewidth]{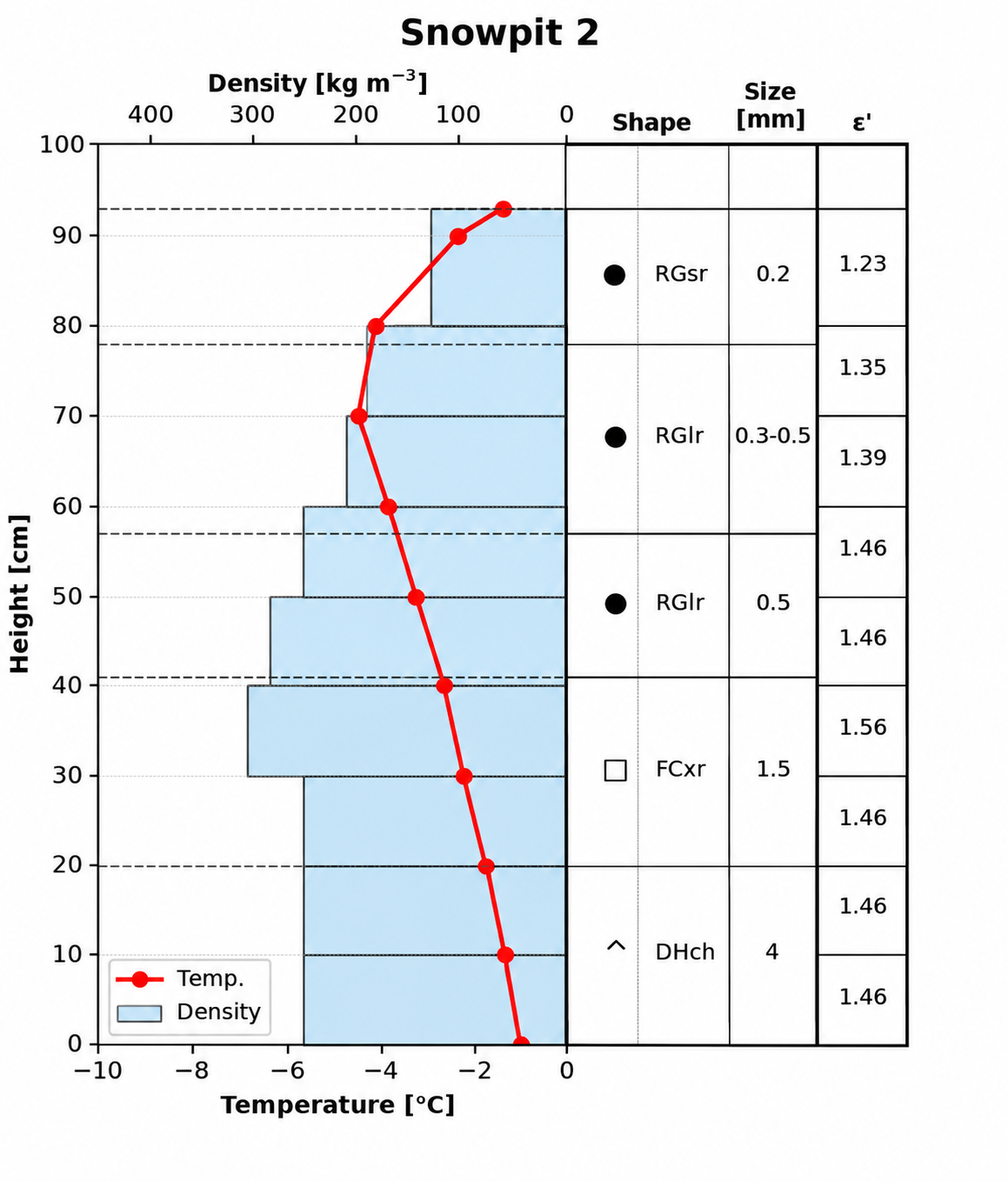}
    \includegraphics[width=0.33\linewidth]{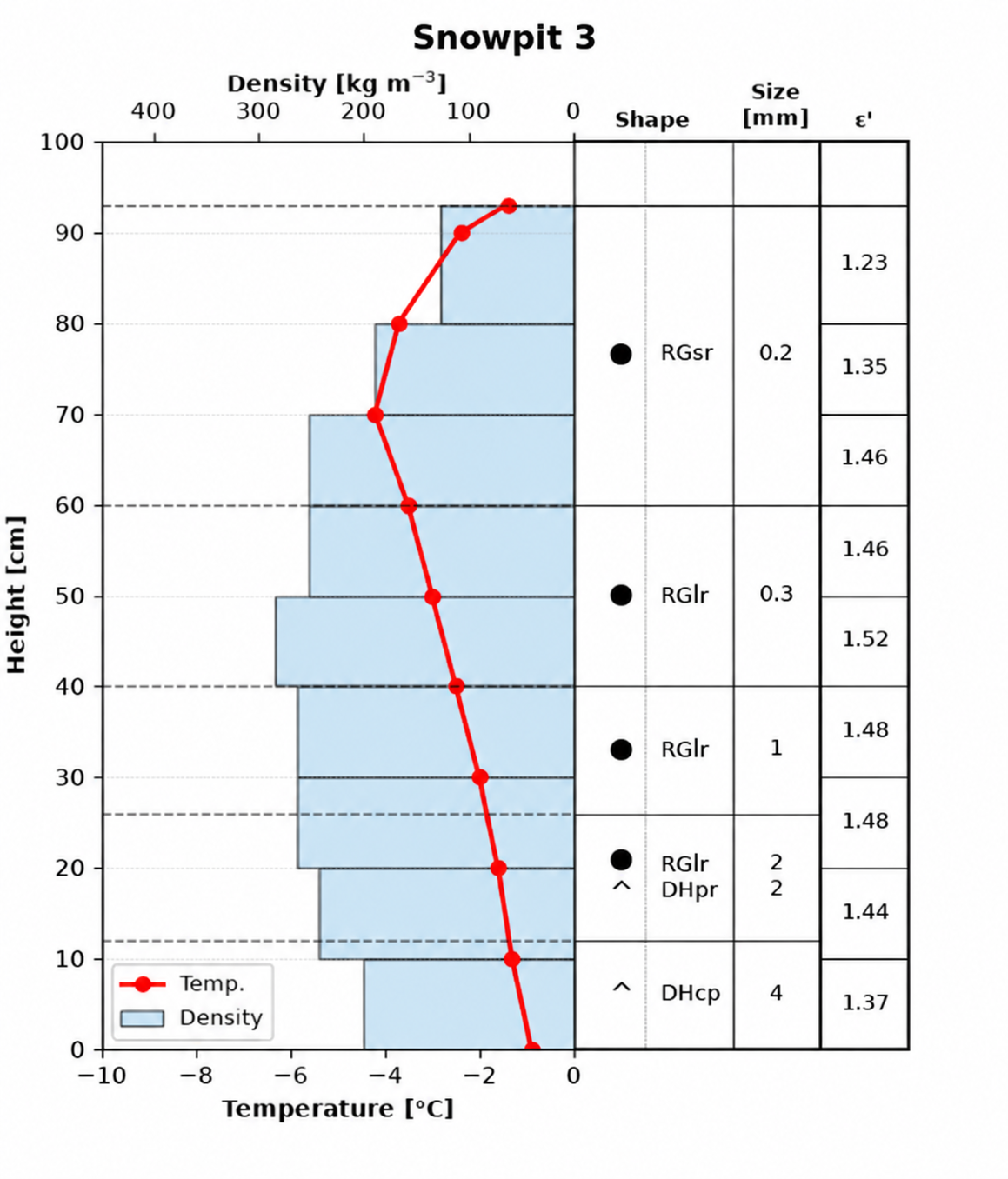}    
    \caption{Schematic representation of the three snow profiles in the scanned area. Each graph shows the temperature profile in red, the density profile sampled at 10 cm vertical resolution with the light blue bars, the grain classification (shape and size, based on \cite{Fierz2009}) and the computed dielectric constant ($\varepsilon'$) relative to the density layers.}
    \label{fig:SnowpitSchematic}
\end{figure*}

As a ground truth reference for the UAV SAR survey, manual snowpits were performed across the study area. Fig. \ref{fig:SnowpitSchematic} shows three representative profiles included in the SAR scene, labelled as Snowpit 1, Snowpit 2, and Snowpit 3, with locations indicated in the map in Fig. \ref{fig:SceneMap}. Before sampling, a detailed visual inspection of the area was conducted to identify optimal locations that best represent the spatial homogeneity of the sensed terrain. At each selected site, a snowpit was excavated to perform an accurate vertical profile. First, continuous vertical temperature measurements were recorded every 10 cm using a thermometer. In the meantime, manual stratigraphic inspection was carried out to delineate layer boundaries, followed by crystal characterisation. For each identified layer, grain type and size were analysed using a black crystal board and an optical hand lens. Finally, snow density profiles were sampled at 10 cm intervals using a metallic cylinder sampler coupled with a dynamometer scale. The analysed profiles reveal high overall homogeneity of the snowpack across the survey area, both in terms of depth and stratigraphy. The snowpack presented an average height of approximately 1 m, characterised entirely by dry snow conditions (LWC = 0\%) due to low air temperatures around 0 $^\circ$C during the field campaign (see Table \ref{tab:snowpit_metadata}). Structurally, the base consists of a 30–40 cm layer of old, metamorphosed snow comprised of coarse, faceted crystals. Above this basal unit, a 50–60 cm layer of small rounded grains dominates, originating from recent snowfalls occurring over the preceding weeks. Transitioning between these two main blocks, rounding faceted crystals were observed, indicating typical transitional metamorphism under decreasing temperature gradients. No major ice crusts were detected throughout the profiles, apart from thin, localized crusts resulting from wind packing or minor melt-freeze cycles within both the upper and lower layers. 
It is worth noting that manual snowpack observations carry a degree of subjectivity \citep{HARPER2003289}; indeed, these localized micro-crusts were too heterogeneous, thin, and weakly consolidated to be measured with objective parameters and formally included as distinct layers in the stratigraphic logs.
Aside from these small features, the physical transitions between strata remain remarkably smooth, suggesting weak dielectric contrasts in the corresponding tomograms \citep{Marshall2012SPATIALVO}. 

\begin{table}[t!]
    \centering
    \caption{Timing and air temperature associated with the snowpit observations conducted on 18 February 2026. Times indicate the start of each snowpit survey and are reported in local time (CET, UTC+1).\vspace{2 mm}}
    \label{tab:snowpit_metadata}
    \begin{tabular}{ccc}
        \hline\hline
        \textbf{Snowpit} &
        \textbf{Start time} &
        \textbf{Air temperature} ($^\circ$C) \\
        \hline
        1 & 13:40 & 0.1 \\
        2 & 15:00 & 0.1 \\
        3 & 15:50 & 0.2 \\
        \hline\hline
    \end{tabular}
\end{table}

\subsection{SNOWAVE observations}
\label{sec:snowave}

\begin{figure}[t!]
    \centering
    \includegraphics[width=\linewidth]{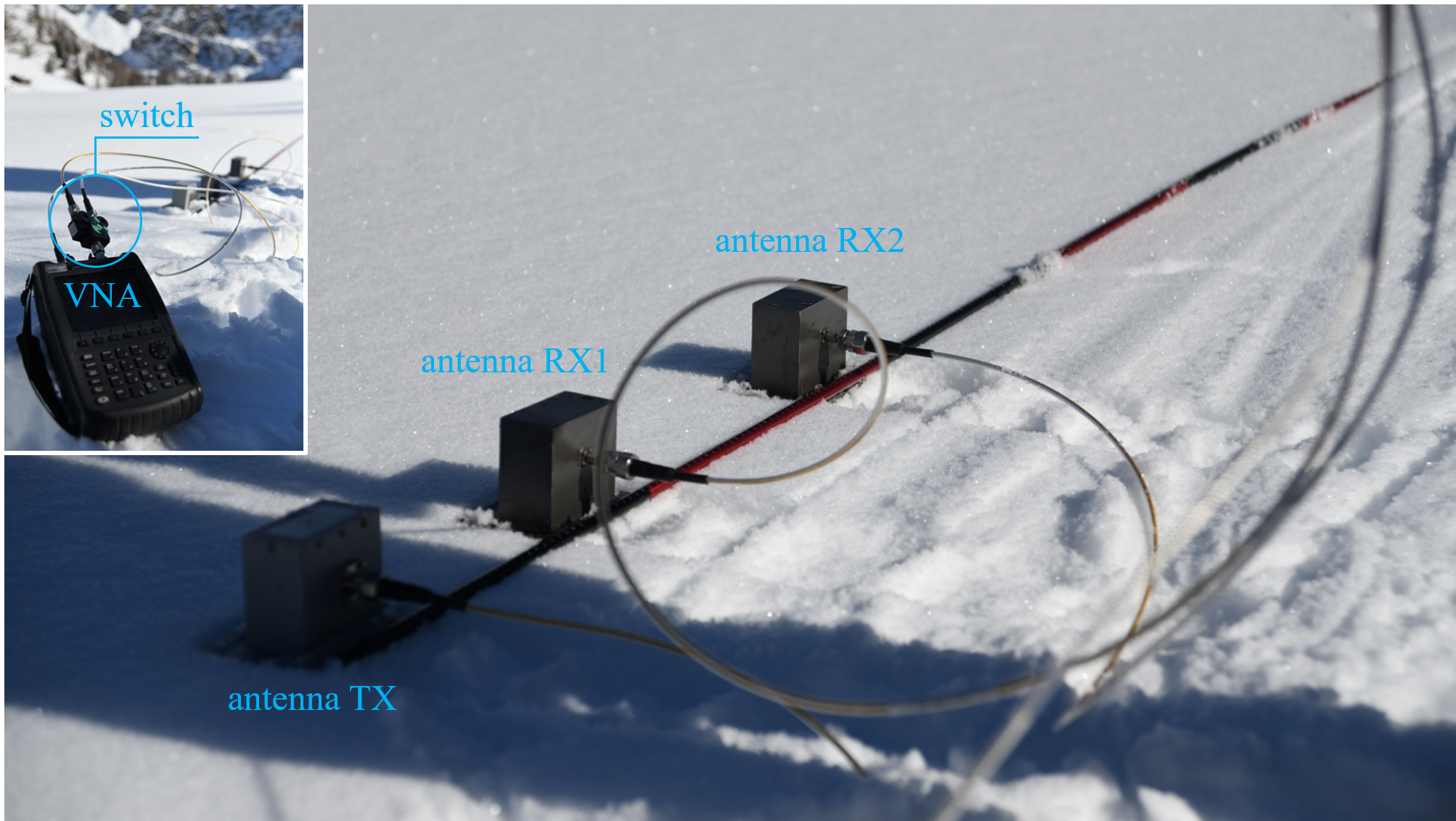}
    \caption{Photograph of the ground-based dual-receiver radar architecture SNOWAVE, used to cross-validate the UAV-based measurements.}
    \label{fig:Snowave}
\end{figure}

As introduced in Section 1, Snowave is a dual-receiver radar architecture, shown in Fig. \ref{fig:Snowave} during the test campaign. It comprises a single transmitting (TX) antenna, and two receiving (RX1 and RX2) antennas. They are driven by a two-ports Vector Network Analyser (VNA), through a mechanical switch, in such a way that each of the two receiving antennas can be alternatively routed to the second port of the VNA. Collecting multiple measurements along different paths across the snowpack, such a ground-based radar architecture can solve a well-posed mathematical system of equations, determining simultaneously the depth of the different interfaces, as well as the wave speed into the snowpack, from the snow-air interface down to each internal interface. The wave speed can be subsequently correlated to the dielectric constant and the snow density in the case of dry snow, or to the dielectric constant, the snow density, and liquid water content in the case of wet snow. \citep{pasian_snowpack_2019,pasian_experimental_2020,espin-lopez_proof--concept_2022,lodigiani_monitoring_2025}. 

For this experimental campaign, SNOWAVE was used to characterise the snowpack at the location of Snowpit 3. The results are summarized in Table \ref{tab:snowave}. More in detail, the average and standard deviation for the position of each interface, measured from the snow-air interface and determined by SNOWAVE, are reported along with the cumulative (i.e., measured from the snow-air interface down to each internal interface) dielectric constant and density.

The combination of snowpit and SNOWAVE observations provides two complementary references for assessing the tomographic reconstruction: the former identifies physical transitions within the snowpack, while the latter identifies internal interfaces through their electromagnetic response.

\begin{table}[t!]
    \centering
    \caption{Experimental results returned by the ground-based dual-receiver radar architecture SNOWAVE, used to cross-validate the UAV-based measurements.\vspace{2 mm}}
    \label{tab:snowave}
    \begin{tabular}{ccc}
        \hline\hline
        \textbf{\emph{d} (cm)} &
        \textbf{$\varepsilon'$} &
        \textbf{$\rho$ (kg/m$^3$)} \\
        \hline
        18 ± 3 & 1.58 ± 0.26 & 317 ± 142 \\
        33 ± 2 & 1.70 ± 0.15 & 383 ± 82 \\
        47 ± 5 & 1.45 ± 0.30 & 246 ± 164 \\
        69 ± 5 & 1.63 ± 0.21 & 344 ± 115 \\
        85 ± 4 & 1.43 ± 0.28 & 235 ± 153 \\
        97 ± 2 & 1.32 ± 0.15 & 175 ± 82 \\
        \hline\hline
    \end{tabular}
\end{table}

%% file: 3_Processing.tex
\section{SAR processing}
\label{sec:sar_processing}

SAR processing comprised three steps: image formation at multiple squint angles, residual phase calibration, and conventional tomographic reconstruction. These steps use established SAR processing methods. The layered snowpack model and its inversion, which are the core of this work, are introduced separately in Section~\ref{sec:snowpack_model_and_inversion}.

\subsection{Image formation}
\label{sec:image_formation}

\begin{figure}[t!]
    \centering
    \includegraphics[width=\linewidth]{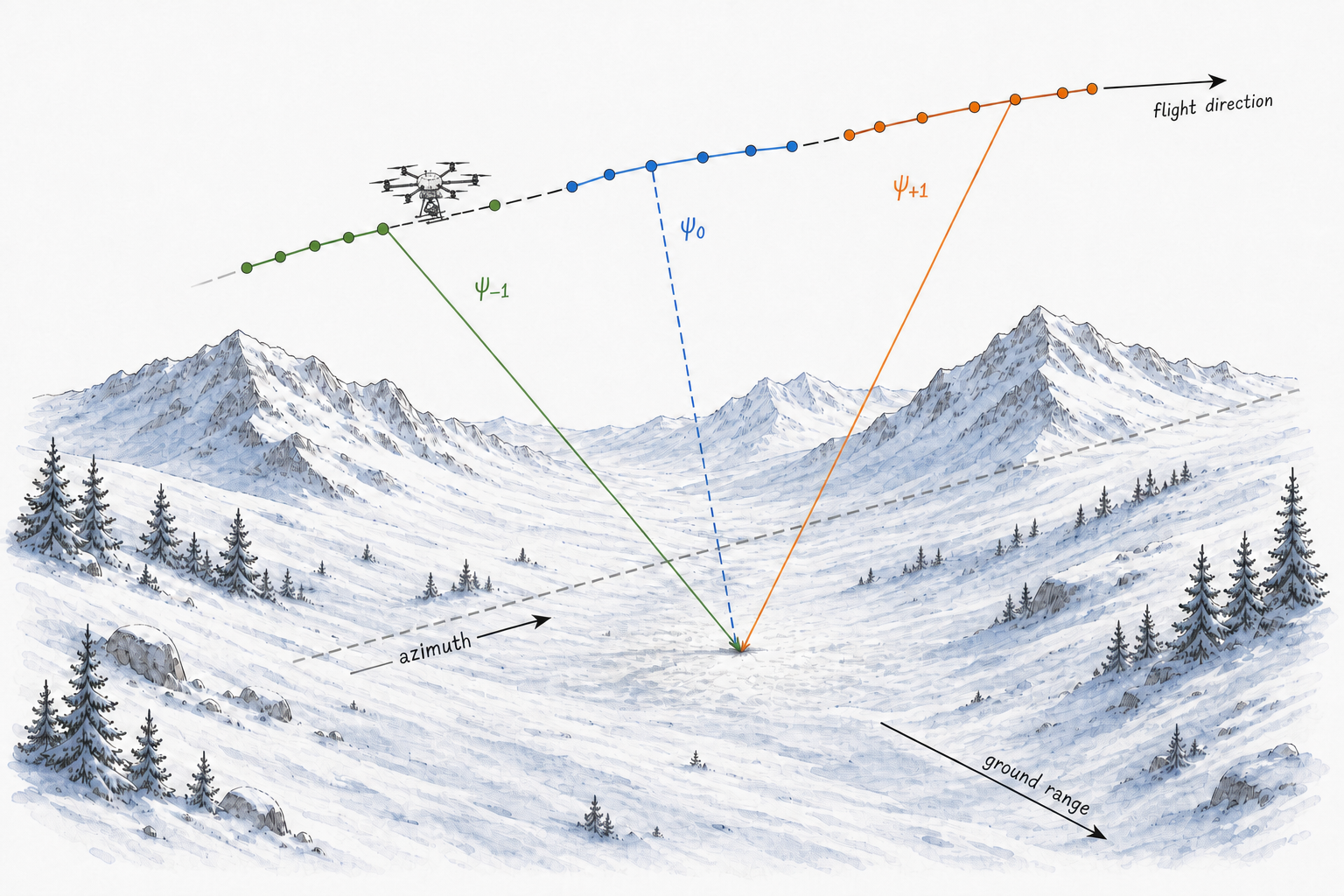}
    \caption{Conceptual illustration of the multi-squint acquisition and processing strategy. Three non-overlapping azimuth subapertures along the UAV trajectory are focused toward the same snow-covered ground location, providing observations at different squint angles.}
    \label{fig:multisquint_scheme}
\end{figure}

The raw data from each UAV pass were focused onto a common reference surface defined by a $10$~m-resolution DEM \citep{tarquini_tinitaly_2023}, producing coregistered single-look complex (SLC) images. Focusing was repeated over separate azimuth subapertures to obtain images of the same area at different squint angles (see Fig.~\ref{fig:multisquint_scheme} for a pictorial representation) with a fixed azimuth resolution of $1$~m.

The multi-squint approach is motivated by two main considerations. First, the inversion model described in Section~\ref{sec:snowpack_model_and_inversion} benefits from a larger number of observations acquired at different squint angles. Second, the non-linear nature of the UAV trajectories makes shorter subapertures preferable, as they reduce variations in acquisition geometry within each focused image \citep{reigber_refined_2006,you_timevarying_2020}. Images acquired at the same squint from successive passes were grouped into a stack for tomographic processing.

\begin{figure}[t!]
    \centering
    \includegraphics[width=\linewidth]{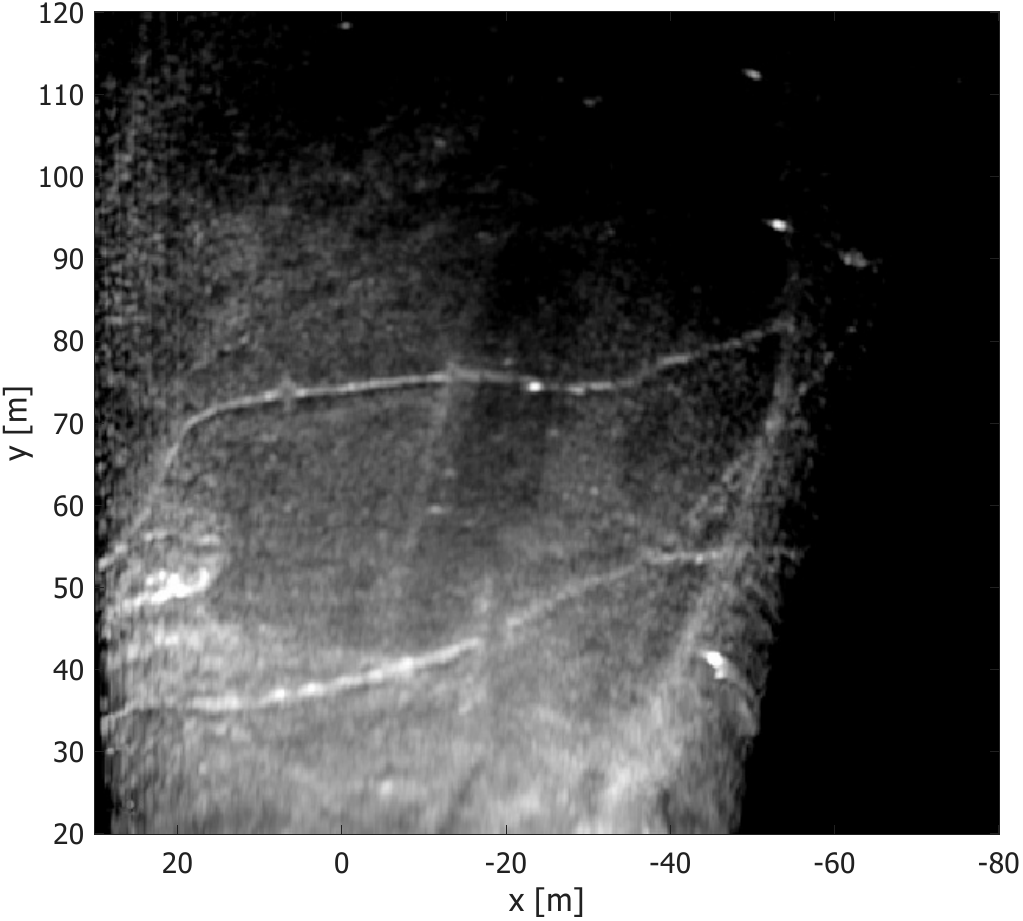}
    \caption{SAR image of the scene obtained by incoherent sum of all the generated images.}
    \label{fig:SAR_image}
\end{figure}

Fig.~\ref{fig:SAR_image} shows the incoherent sum of all the generated focused images, providing an overview of the entire scene.

\subsection{Phase calibration}
\label{sec:phase_calibration}

Residual errors in the navigation data introduce phase differences between passes that can affect the tomographic reconstruction. These errors were estimated using a three-dimensional extension \citep{Manzoni_3DPCDL} of the Phase Centre Double Localisation method \citep{tebaldini_phase_2016}. The corrected trajectories were then used to refocus the SLC images.

\subsection{Conventional SAR tomography}
\label{sec:conventional_tomography}

\begin{figure}[t!]
    \centering
    \includegraphics[width=\linewidth]{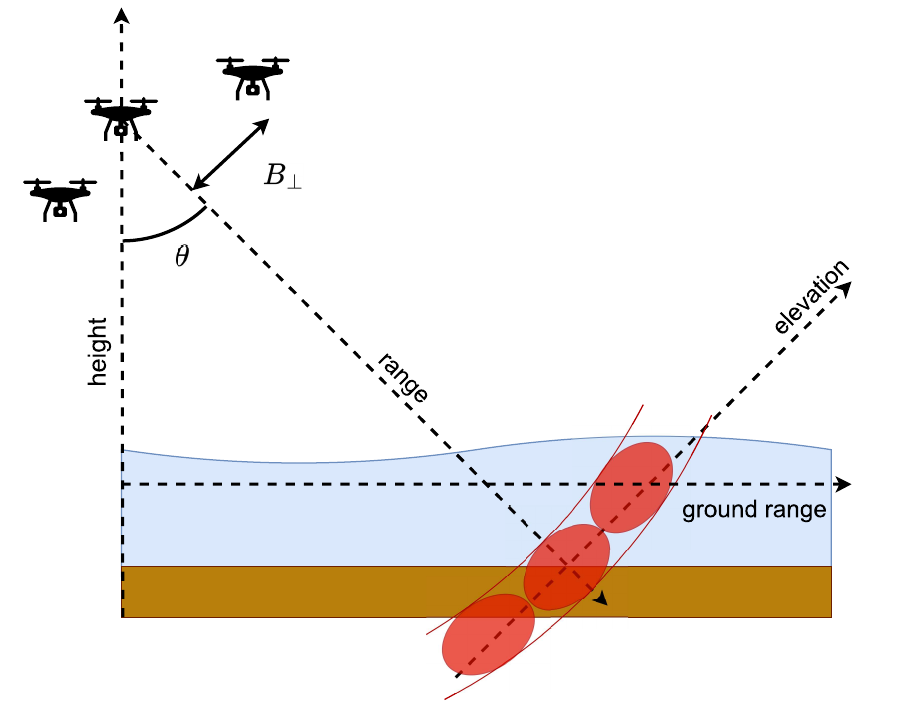}
    \caption{Schematic representation of the TomoSAR acquisition geometry. The red outlines indicate the resolution cells in range and elevation.}
    \label{fig:TomoScheme}
\end{figure}

TomoSAR extends conventional SAR imaging to the third spatial dimension by combining acquisitions collected from different flight tracks \citep{reigber2000,fornaro_three-dimensional_2003,rambour_interferometric_2020}. While conventional SAR imaging resolves scatterers in range and azimuth, contributions originating at different elevations may remain superimposed within the same resolution cell. As illustrated in Fig.~\ref{fig:TomoScheme}, the spatial separation between flight tracks forms a synthetic aperture in elevation, enabling the discrimination of scattering contributions along the direction perpendicular to the radar line of sight.

The resolution in slant range is determined by the transmitted bandwidth $B$ and, assuming free-space propagation, is given by

\begin{equation}
    \Delta r \simeq \frac{c}{2B},
    \label{eq:range_resolution}
\end{equation}

where $c$ is the speed of light in vacuum. In contrast, the tomographic resolution in elevation depends on the total perpendicular baseline aperture $B^{tot}_\perp$ and can be approximated as \citep{tebaldini_imaging_2016}

\begin{equation}
    \Delta e \simeq
    \frac{\lambda R}{2B^{tot}_\perp},
    \label{eq:elevation_resolution}
\end{equation}

where $\lambda$ is the radar wavelength and $R$ is the slant-range distance to the reference surface. For an off-nadir angle $\theta$, the corresponding vertical resolution at constant slant range is

\begin{equation}
    \Delta z \simeq \Delta e\sin\theta
    \simeq \frac{\lambda R\sin\theta}{2B^{tot}_\perp},
    \label{eq:vertical_resolution}
\end{equation}

The ability to distinguish scatterers at different heights originates from the baseline-dependent propagation phase. When SAR acquisitions are focused onto a common reference surface, scatterers located away from this surface are characterized by a residual phase difference between acquisitions. For two acquisitions $a$ and $b$, the phase difference associated with a scatterer at height $z$ can be approximated as

\begin{equation}
    \phi_{a,b}(z) \simeq -dk_z^{a,b}z,
    \label{eq:height_phase_relation}
\end{equation}

where $dk_z^{a,b}$ is the differential vertical wavenumber, expressed in radians per metre, which describes the sensitivity of the interferometric phase to variations in scatterer height.

When the separation between flight tracks is small compared with the distance to the scene, the differential vertical wavenumber can be approximated as \citep{tebaldini_fdm_2024}

\begin{equation}
    dk_z^{a,b} \simeq
    \frac{4\pi B_\perp^{a,b}}
         {\lambda R\sin\theta},
    \label{eq:vertical_wavenumber_baseline}
\end{equation}

where $B_\perp^{a,b}$ is the perpendicular baseline between acquisitions $a$ and $b$, defined as the component of their spatial separation perpendicular to the line of sight in the range-height plane.

The total baseline aperture determines the nominal Fourier resolution, while the distribution of baselines governs the sidelobe structure and ambiguities of the tomographic response \citep{lombardini_adaptive_2003}.

These resolution limits are particularly relevant to snowpack imaging, where adjacent scattering interfaces may be separated by distances smaller than the nominal system resolution. However, super-resolution techniques can overcome these limits under favourable conditions by exploiting additional assumptions on the scattering distribution \citep{budillon_three-dimensional_2011,budillon_localization_2014}. In the following section, the physical structure of the snowpack is exploited to formulate a dedicated coherence model for super-resolution tomographic inversion.

%% file: 4_ModelAndInversion.tex
\section{Multi-layer snowpack model and inversion}
\label{sec:snowpack_model_and_inversion}

\subsection{Multi-layer snowpack coherence model}
\label{sec:layered_coherence_model}

Seasonal snowpacks develop as sequences of layers formed under different meteorological and metamorphic conditions. Variations in density, grain morphology, and electromagnetic properties between adjacent layers can produce enhanced radar backscatter at their interfaces, as observed in previous high-resolution ground-based experiments \citep{rekioua_permittivity_2017,frey_tomographic_2018}. Furthermore, over the moderate local slopes considered in this study, the main snowpack interfaces are assumed to be approximately parallel to the underlying terrain.

\begin{figure}[t!]
    \centering
    \includegraphics[width=\linewidth]{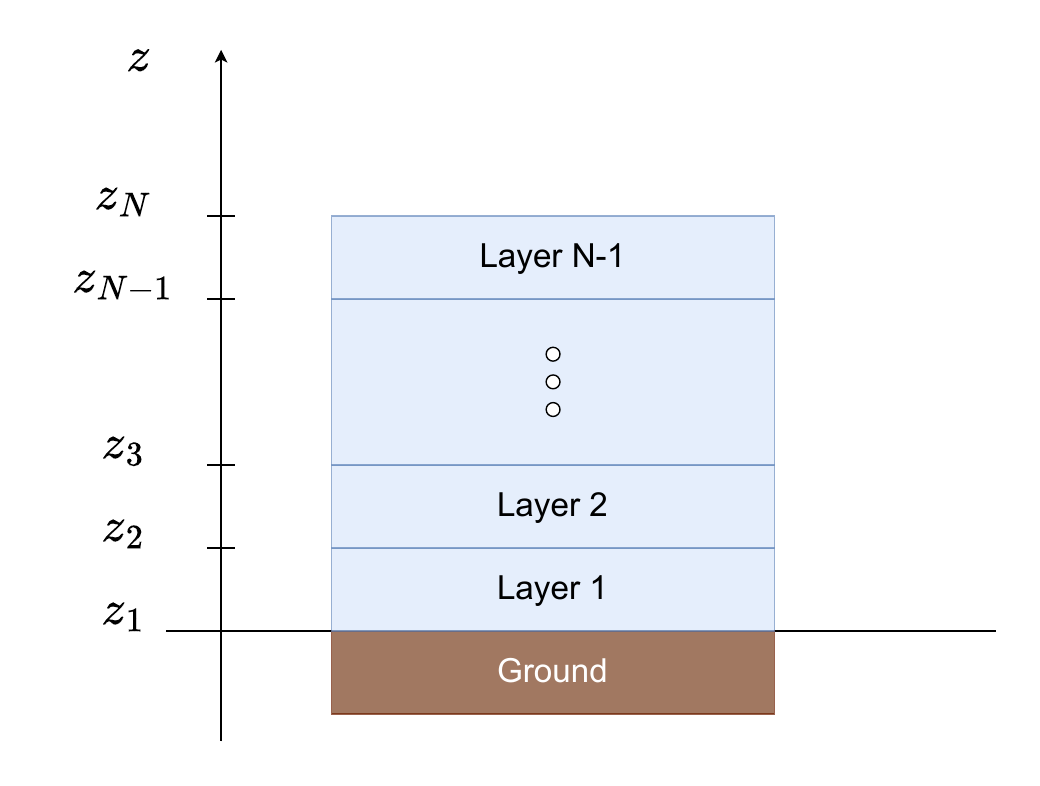}
    \caption{Conceptual representation of the sparse snowpack model. The radar response is represented by a limited set of scattering interfaces associated with electromagnetic contrasts at the air-snow boundary, within the snowpack, and at the snow-ground boundary.}
    \label{fig:SnowpackScheme}
\end{figure}

Based on these physical considerations, the snowpack response is modelled as the superposition of contributions from a limited number of spatially distributed scattering interfaces, as illustrated in Fig.~\ref{fig:SnowpackScheme}. The scattering distribution is therefore assumed to be sparse along the direction normal to the terrain, while each interface extends spatially along the other two dimensions. This representation differs from conventional sparse tomographic models in which the scattering contributions are modelled as individual point scatterers.

\begin{figure}[t!]
    \centering
    \includegraphics[width=\linewidth]{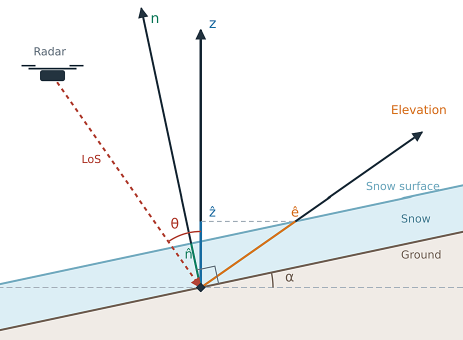}
    \caption{Schematic representation of the TomoSAR acquisition geometry over sloping terrain. The highlighted segments show the snowpack extent measured along the elevation, vertical, and terrain-normal directions.}
    \label{fig:dkz_geometry}
\end{figure}

To account for the local terrain slope, the model is formulated in the local coordinate system illustrated in Fig.~\ref{fig:dkz_geometry}. Interface positions are expressed through the terrain-normal coordinate $n$, hereafter referred to as height or normal height. The differential interferometric wavenumber along this direction, $dk_n$, is related to the differential vertical wavenumber $dk_z$ through

\begin{equation}
    dk_n=\dfrac{\sin\theta}{\sin{(\theta-\alpha)}}dk_z.
\end{equation}
where $\alpha$ is the terrain slope in the line-of-sight plane and $\theta$ is the off-nadir angle. 

The proposed model operates on the coherence matrix $\Gamma$, whose elements are the normalised correlations between pairs of SLC images.

Consider first the contribution of a single planar scattering interface located at height $n_i$. Unlike an ideal point scatterer, a spatially distributed interface is subject to geometric decorrelation arising from differences in the spatial frequency spectra observed by different acquisitions \citep{gatelli_wavenumber_1994}. The magnitude of its theoretical coherence is therefore described by a decorrelation matrix $\Gamma_L$, which depends on both the transmitted bandwidth and the acquisition geometry. The corresponding coherence phase encodes the interface height through the differential terrain-normal wavenumber $dk_n$.

Assuming that the scattering contributions from different interfaces are mutually uncorrelated, the theoretical coherence matrix of a multi-layer snowpack can be expressed as

\begin{equation}
    \Gamma^{\mathrm{th}}=\sum_i
    \sigma_i^2\,\Gamma_L\odot
    \exp\left[-j\,dk_nn_i\right]
    +\sigma_w^2\mathbf{I},
\label{eq:coherence_model}
\end{equation}

where $\sigma_i^2$ denotes the relative scattering power associated with the $i$-th interface, $\sigma_w^2$ accounts for the uncorrelated noise contribution, and $\odot$ denotes the element-wise product.

The proposed formulation thus incorporates two complementary aspects of the physical structure of the snowpack: the limited number of dominant scattering interfaces and the coherence properties associated with their spatially distributed nature.

\subsection{Sparse model inversion}
\label{sec:model_inversion}

The inversion aims to retrieve the heights and relative scattering powers of the interfaces that best explain the observed coherence matrices.

Vectorisation of Eq.~\ref{eq:coherence_model} for a single image stack yields an observation vector $\mathbf{g}$ and a geometry-dependent dictionary $\mathbf{A}$. Each column of $\mathbf{A}$ describes the theoretical coherence response of a planar scattering interface located at a candidate height on the reconstruction grid.

The physical assumption that the radar response originates predominantly from a limited number of interfaces naturally leads to a sparse inverse problem. Defining $\boldsymbol{\sigma}^2$ as the vector of interface powers, the solution is obtained as

\begin{equation}
    \hat{\boldsymbol{\sigma}}^2=
    \arg\min
    \left\|\mathbf{g}-\mathbf{A}{\boldsymbol{\sigma}}^2\right\|_2^2
    +\delta\left\|{{\boldsymbol{\sigma}}^2}\right\|_p^p,
    \qquad 0<p\leq1,
\label{eq:cs_single_squint}
\end{equation}

where the first term measures the discrepancy between the observed and modelled coherences, while the second promotes sparsity in the reconstructed scattering distribution. The regularisation parameter $\delta$ controls the trade-off between data fidelity and sparsity.

The inversion is performed using $p=0.5$, resulting in a non-convex sparsity-promoting penalty \citep{candes_enhancing_2008,chartrand_iteratively_2008}. Under favourable observation conditions, the introduction of sparsity constraints enables the separation of scattering contributions at distances smaller than the nominal Fourier resolution \citep{zhu_demonstration_2012,budillon_localization_2014,fornaro_multilook_2014}.

Each squint angle $s$ is associated with its own differential terrain-normal wavenumbers $dk_n^s$ and decorrelation matrix $\Gamma_L^s$. Vectorising the corresponding coherence model yields an observation vector $\mathbf{g}^s$ and a dictionary $\mathbf{A}^s$. 
Assuming that the scattering properties of the interfaces remain approximately constant over the investigated squint angles, the different observations can be jointly inverted to estimate a common interface-power vector:

\begin{equation}
\hat{\boldsymbol{\sigma}}^2=
\arg\min
\sum_s \left\|\mathbf{g}^{s}-\mathbf{A}^{s}\boldsymbol{\sigma}^2\right\|_2^2
+\delta\left\|\boldsymbol{\sigma}^2\right\|_p^p.
\label{eq:cs_inversion}
\end{equation}

This formulation extends the single-squint model in Eq.~\ref{eq:cs_single_squint} without changing the physical representation of the snowpack. Joint use of the squint-dependent observations increases the measurement diversity and reduces sensitivity to the geometry of any individual subaperture, thereby improving the stability of the retrieved interface coordinates.

%% file: 5_DerivationAndInterpretation.tex
\section{Derivation and interpretation of snow products}
\label{sec:snow_products}

\begin{figure}[t!]
    \centering
    \includegraphics[width=\linewidth]{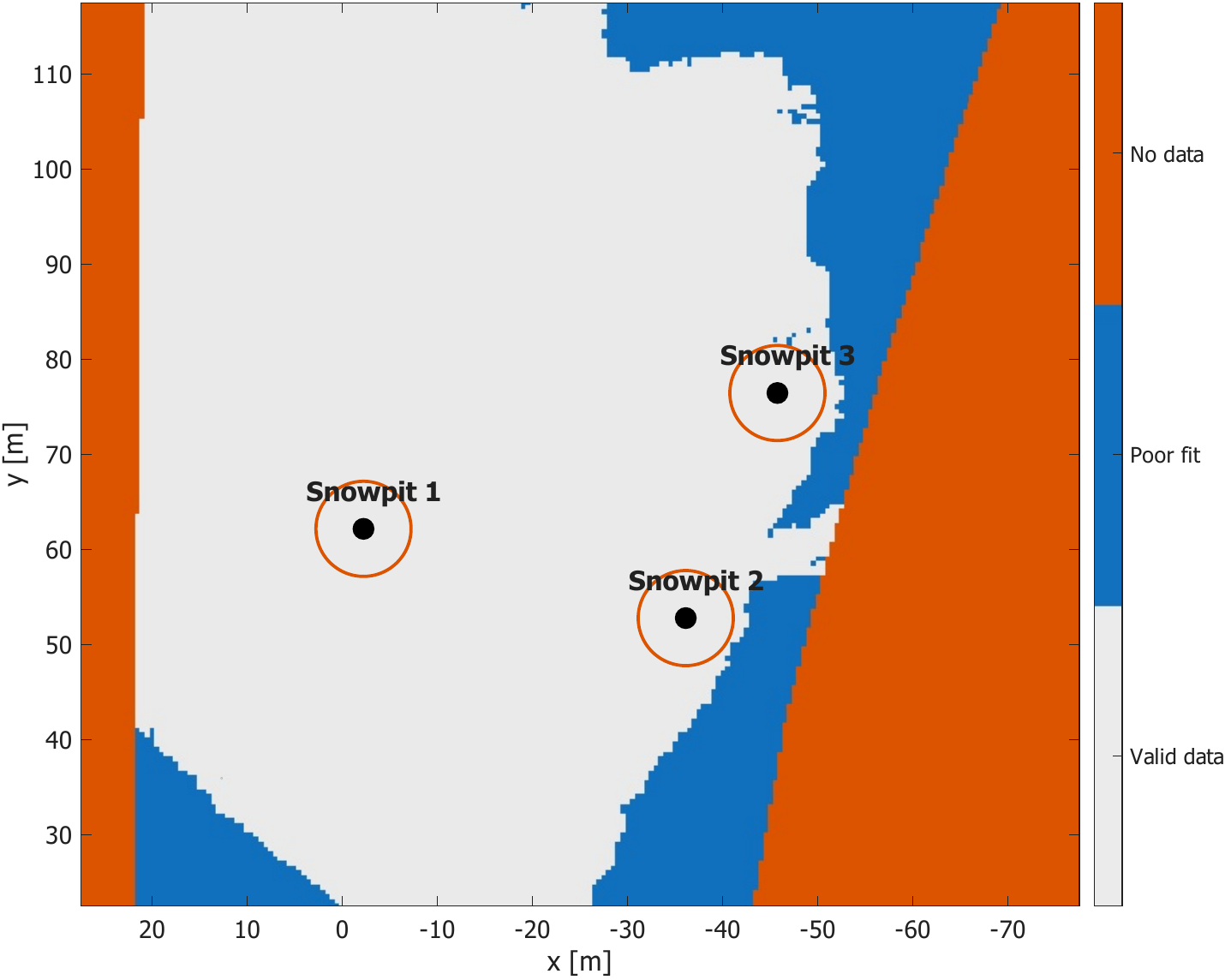}
    \caption{Quality mask applied before deriving the snow products. Orange indicates missing-data regions associated with insufficient angular diversity, while light blue identifies pixels excluded because of poor model fit. White pixels are retained for quantitative analysis. Black dots mark the snowpit locations, and red circles delineate the $5$~m-radius neighbourhoods used to compute the mean profiles shown in Fig.~\ref{fig:snowpitComparison}.}
    \label{fig:totalMask}
\end{figure}

First, a quality-control procedure is applied to the tomographic reconstruction obtained from the inversion of the proposed model. Figure~\ref{fig:totalMask} shows the quality-control mask used in this study. Orange regions indicate areas with insufficient angular diversity, while light-blue regions identify pixels excluded because of a poor fit between the observations and the reconstructed model. The remaining white regions identify the valid area from which snow products can be derived.

For each valid pixel, the sparse inversion returns a set of scattering contributions rather than snow properties directly. The contribution at the lowest height coordinate is associated with the snow-ground boundary. This assumption is supported by previous ground-based X-band radar experiments \citep{rekioua_permittivity_2017,frey_tomographic_2018}, which reported strong backscattering contributions from the snow-ground interface under dry-snow conditions.

The tomographic profiles are then shifted along the normal height coordinate to align the identified snow-ground interfaces at $n_g=0$. This step is required in order to compensate for residual topographic error and to compare the profiles from different pixels.

Since the forward model does not account for refraction, the reconstructed interface coordinates represent apparent distances. For this reason, a spatially varying refraction-correction map was generated by simulating the acquisition geometry over the same DEM used to process the experimental data. The simulated scene comprised a uniform $1$~m-thick snowpack with a constant relative permittivity $\varepsilon_s=1.5$. At each point of the synthetic grid, the refracted propagation path was determined according to Fermat's principle, and the ratio between the apparent and true snow depths was calculated. This ratio was subsequently interpolated onto the grid of the experimental products and used to rescale the tomographic profiles along the height direction.

Refraction-induced displacements in azimuth and ground range were calculated to be on the order of a few centimetres and were therefore neglected, since the covariance matrix associated with each output pixel is estimated through spatial averaging over a $5\times5$~m window.

\begin{figure*}[t!]
    \centering
    \includegraphics[width=.65\linewidth]{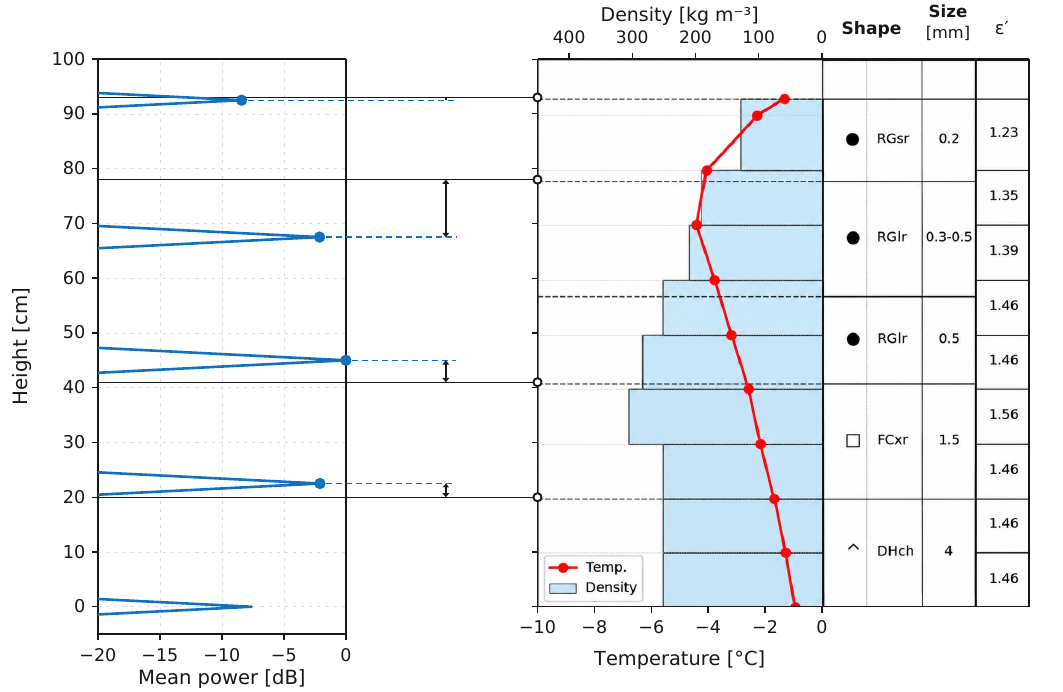}
    \caption{Illustration of the matching procedure between reconstructed and measured snowpack interfaces (Snowpit~2, in this case). Morphological transitions identified in the snowpit measurements (changes in the "Shape" column, right panel) are matched with the reconstructed interfaces (blue dashed lines) to minimize the RMSE of their height coordinates.}
    \label{fig:InterfaceMatching}
\end{figure*}

The contributions reconstructed above the snow-ground boundary are treated as candidate internal or surface interfaces. Their physical interpretation is evaluated by comparing their height coordinates with the observed variations in snow grain morphology from the snowpit measurements.

To quantify the agreement between the two quantities, a root-mean-square error (RMSE) metric is adopted. Since the number of reconstructed interfaces may differ from the number of measured ones, the RMSE is computed using an optimal matching procedure that minimises the sum of squared differences between their height coordinates while preserving their vertical ordering.

\begin{equation}
    \mathrm{RMSE} =
    \sqrt{\dfrac{1}{K}\sum_{k=1}^{K}
    \left(\hat{n}_k-n_k\right)^2}
    \label{eq:rmse}
\end{equation}

where $\hat{n}_k$ and $n_k$ denote the normal-height coordinates of the reconstructed and measured interfaces, respectively, and $K$ is the number of matched interface pairs. An example of the matching procedure is illustrated in Fig.~\ref{fig:InterfaceMatching}.

Since the matching procedure does not necessarily involve all reconstructed and measured interfaces, the RMSE alone does not fully characterize the reconstruction performance. It is therefore interpreted together with the spatial distribution of the number of reconstructed interfaces per pixel.

%% file: 6_Results.tex
\section{Results}
\label{sec:results}

\begin{figure*}[t!]
    \centering
    \includegraphics[width=1\linewidth]{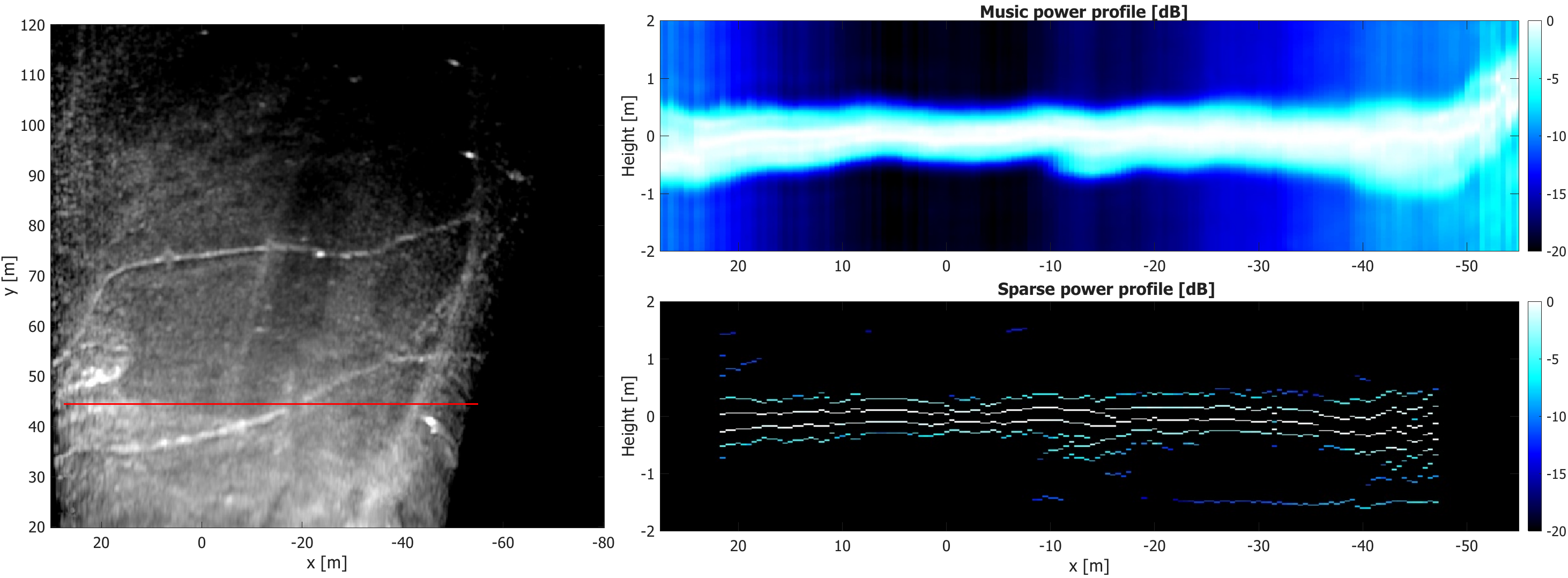}
    \caption{Visual comparison of the MUSIC and sparse reconstructions before post-processing. The reference two-dimensional SAR image is shown on the left, with the red line indicating the position of the tomographic slice at ground range $y=45$ m. The corresponding MUSIC response and sparse reconstruction are shown in the upper-right and lower-right panels, respectively.}
    \label{fig:MUSIC_Sparse_Comparison}
\end{figure*}

Fig.~\ref{fig:MUSIC_Sparse_Comparison} shows a tomographic slice at ground range $y=45$~m reconstructed with both MUSIC and sparse approaches before post-processing, together with the corresponding two-dimensional SAR image of the scene. 

MUSIC \citep{stoica_music_1989} is a standard processing technique that produces a profile whose peaks indicate the estimated positions of scattering contributions along the height direction, without imposing an explicit model of the snowpack structure.
Although variations within this profile may suggest internal heterogeneity, they cannot be directly associated with individual interfaces because of the limited nominal tomographic resolution.
The proposed sparse reconstruction instead represents the observed response through a small number of discrete contributions separated by regions of negligible power, consistent with the layered-interface model introduced in Section~\ref{sec:snowpack_model_and_inversion}.
These sparse contributions are interpreted as candidate scattering interfaces associated with the air-snow and snow-ground boundaries, as well as with transitions between snow layers exhibiting different grain morphologies.

\subsection{Snowpack stratigraphy}
\label{sec:internal_layering}

After post-processing, the coordinates and relative powers of the reconstructed interfaces are compared with the stratigraphic profiles measured in the snowpits and, for Snowpit 3, with the SNOWAVE observations

\begin{figure*}[t!]
    \centering
    \includegraphics[width=.85\linewidth]{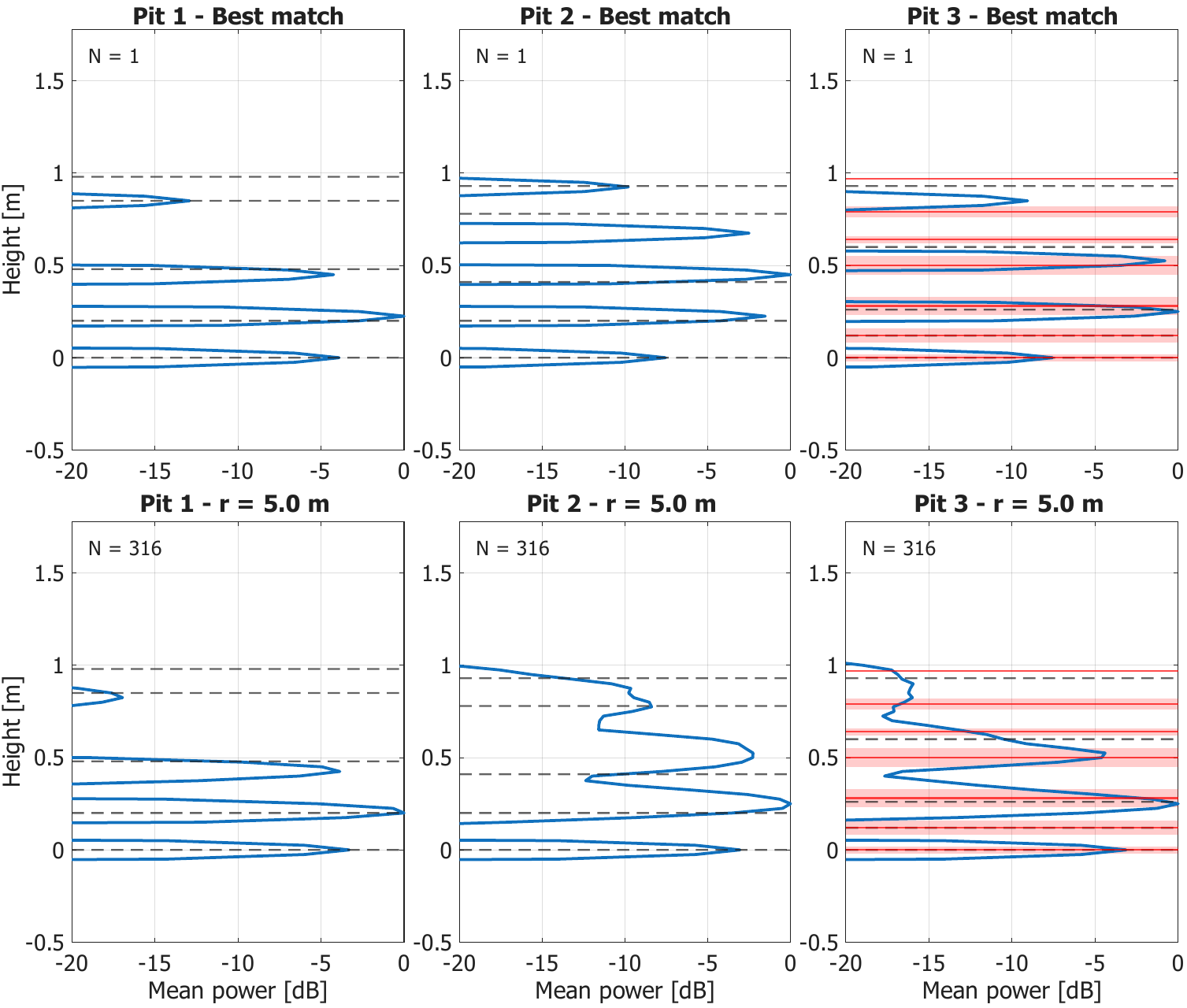}
    \caption{Comparison between the reconstructed interface-power profiles and the independent snow observations. Columns correspond, from left to right, to Snowpits~1, 2, and 3. The upper row shows the best-matching individual pixel within $5$~m of each snowpit, while the lower row shows the mean profile computed over all valid pixels within the same radius. The best-matching pixel is defined as the profile with the lowest RMSE relative to the measured snowpit stratigraphy, according to Eq.~\ref{eq:rmse}. The Snowpit~3 panels additionally include the layer-height estimates obtained from SNOWAVE (red); the associated vertical intervals represent $\pm$ one standard deviation. The value $N$ reported in each panel indicates the number of pixels contributing to the corresponding profile.}
    \label{fig:snowpitComparison}
\end{figure*}

Figure~\ref{fig:snowpitComparison} compares the corrected SAR profiles (in blue) with the morphological transitions recorded at Snowpits~1, 2, and 3 (dashed lines). For each snowpit, two profiles are shown: the individual pixel with the lowest RMSE within $5$~m and the mean profile over all valid pixels within the same radius.
The mean profile is computed for two main reasons: first, the snowpit locations are subject to uncertainties of a few metres; second, spatially persistent interfaces should remain visible in the mean profile, including weak contributions that may not be recovered at every individual pixel.
Averaging also reduces the influence of isolated outliers and residual reconstruction artefacts. Narrow peaks indicate consistency among the reconstructed interface coordinates, whereas broader peaks suggest greater spatial variability.

Snowpit~1 shows excellent agreement between the estimated and measured interfaces associated with morphological changes, with the exception of the uppermost interface. This is consistent with previous experiments, in which the air-snow interface was characterized by a very weak radar return \citep{tebaldini_high_2013,frey_tomographic_2018}.

Snowpit~2 also shows good agreement with the in situ measurements, with the shallowest interface being identified in this case. The peaks are broader than those observed at Snowpit~1, indicating some spatial variability in the estimated interface heights.

For Snowpit~3, the independent interface height estimates provided by SNOWAVE are also shown as red lines, with shaded red regions indicating $\pm$ one standard deviation around each estimate. In the upper part of the snowpack, the SAR reconstruction exhibits a relatively weak and vertically distributed response between approximately $0.8$ and $1.0$~m, spanning the two uppermost interfaces identified by SNOWAVE. The SNOWAVE interface at approximately $0.8$~m coincides with a density change recorded in the snowpit, although no distinct morphological transition is observed at this height.

In the central part of the profile, a pronounced peak at approximately $0.5$~m can be seen. This coordinate coincides with a marked change in the dielectric permittivity, but not with a corresponding morphological transition in the snowpit observations. A contribution at approximately the same coordinate is also identified by SNOWAVE. The SAR response extends with lower power towards the morphological transition located at approximately $0.6$~m, which is also identified by SNOWAVE. Although the dominant SAR peak aligns with the dielectric discontinuity, the available height resolution does not allow the respective contributions of this transition and the nearby morphological change to be separated.

Near the base of the snowpack, SNOWAVE identifies an interface at approximately $0.12$~m, whereas no corresponding contribution is observed in the UAV TomoSAR reconstruction. The snowpit measurements indicate that the morphological properties vary gradually between the two basal layers. The associated electromagnetic response may therefore be too weak to generate a distinct sparse contribution at X-band. The different operating frequencies and sensitivities of the two radar systems may also contribute to this discrepancy.

\begin{figure}[t!]
    \centering
    \includegraphics[width=\linewidth]{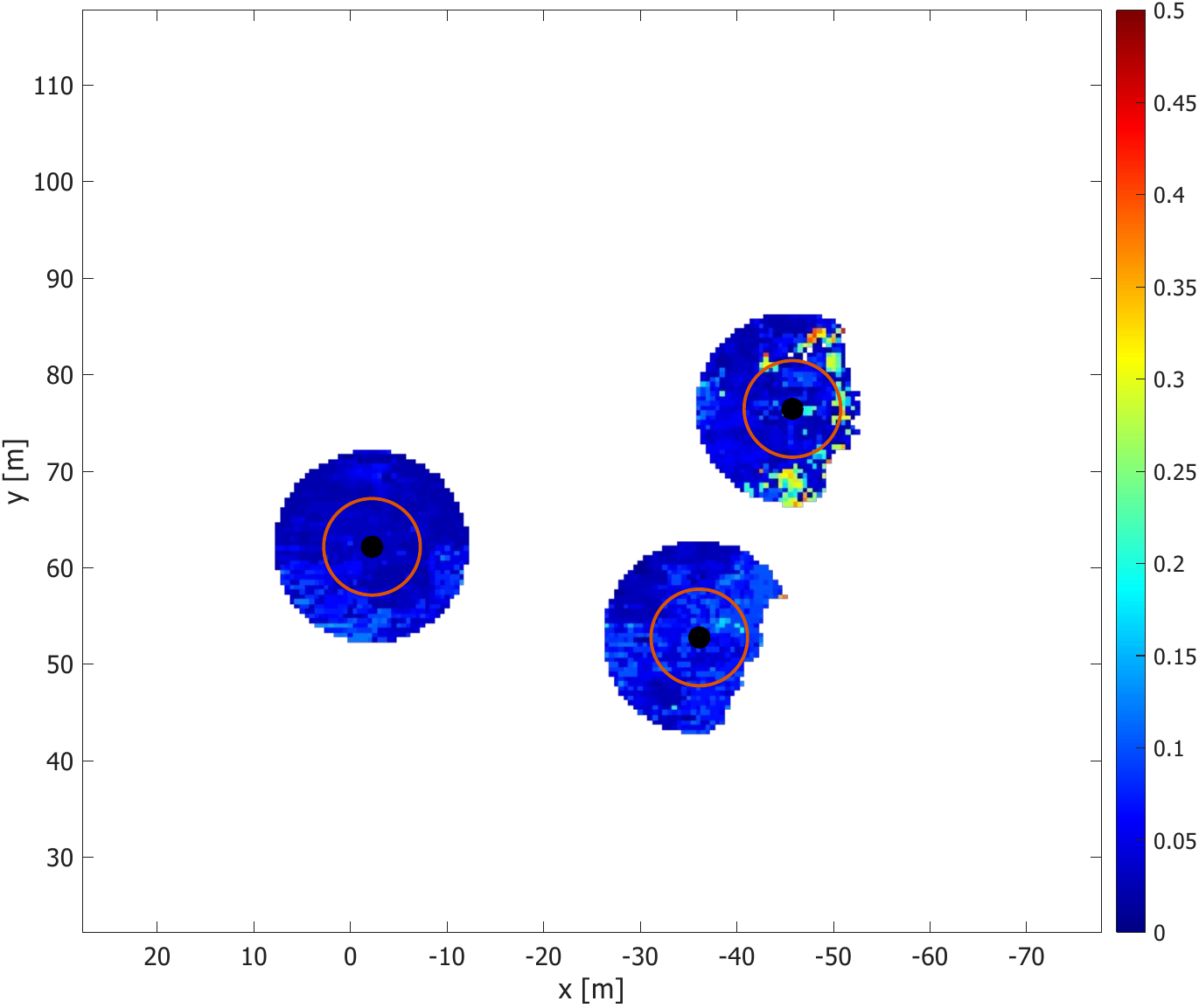}
    \caption{RMSE (in metres) between the reconstructed and snowpit interface coordinates for pixels within $10$ m of each snowpit. Pixels excluded by the quality-control mask are not shown.}
    \label{fig:rmse}
\end{figure}

\begin{figure}[t!]
    \centering
    \includegraphics[width=\linewidth]{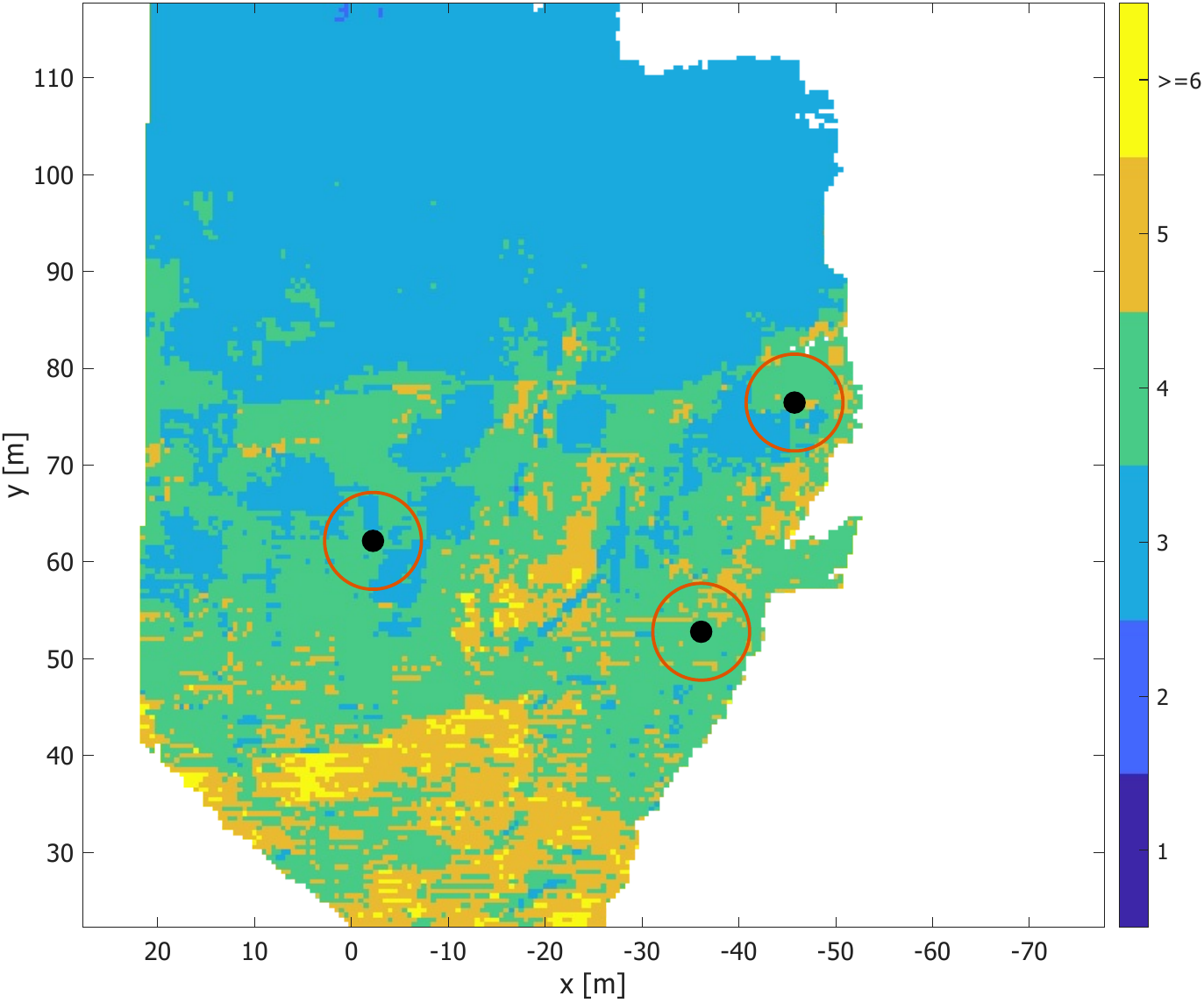}
    \caption{Map of the number of reconstructed scattering interfaces. Pixels excluded by the quality-control mask are not shown.}
    \label{fig:interfaceNumber}
\end{figure}

The spatial distributions of the RMSE and the number of reconstructed interfaces are shown in Figs. \ref{fig:rmse} and \ref{fig:interfaceNumber}, respectively. The RMSE is computed according to Eq. \ref{eq:rmse} for each valid pixel within $10$~m of the snowpit locations, while the second map reports the number of reconstructed interfaces over the whole scene. Around Snowpit~1, the RMSE is consistently low and the prevailing number of reconstructed interfaces ranges between three and four, supporting the spatial consistency observed in the mean profile. Low RMSE values are also obtained around Snowpits~2 and 3, although a limited number of outliers are present, especially around Snowpit~3. Overall, the two metrics indicate that the retrieval is spatially stable in near range.

For ground range coordinates greater than $80$ m, the number of estimated interfaces is consistently equal to 3. This suggests that the coarser nominal height resolution ($\approx0.6$~m or more) does not allow for an accurate retrieval of the interface coordinates.

\subsection{Snow-depth estimate}
\label{sec:snow_depth_results}

\begin{figure}[t!]
    \centering
    \includegraphics[width=\linewidth]{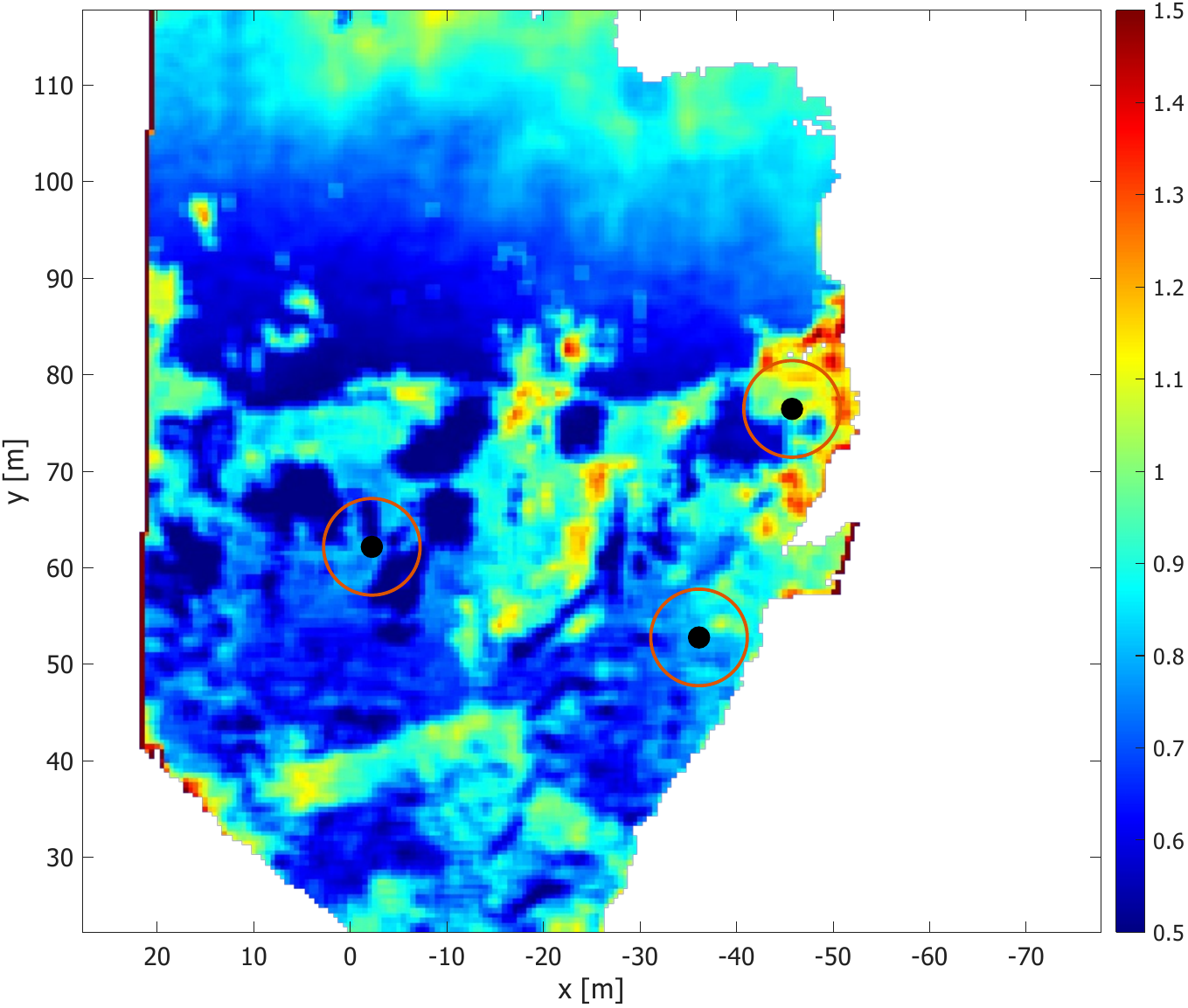}
    \caption{Snow-depth estimate map. Pixels excluded by the quality-control mask are not shown.}
    \label{fig:cs_snow_depth}
\end{figure}

Snow depth can be derived from the reconstructed scattering interfaces by identifying the air-snow and snow-ground boundaries. Two different estimation approaches are considered, depending on whether the individual pixel reconstructions or the spatially averaged tomographic profiles are analysed.

A spatially distributed snow-depth estimate is obtained by computing, for each valid pixel, the distance between the lowest and uppermost reconstructed scattering contributions. The resulting snow-depth map is shown in Fig.~\ref{fig:cs_snow_depth}.

This pixel-wise estimate relies on the assumption that the uppermost reconstructed contribution corresponds to the air-snow interface. As discussed in Section~\ref{sec:internal_layering}, however, this interface is characterised by a weak radar response and is not consistently retrieved at individual pixels. Consequently, the pixel-wise snow-depth estimates are generally lower than the in situ measurements, which range from approximately $0.9$ to $1.0$~m.

Alternatively, snow depth can be estimated directly from the spatially averaged tomographic profiles shown in Fig.~\ref{fig:snowpitComparison}. Rather than averaging the individual snow-depth estimates, this approach exploits the spatial persistence of scattering contributions to facilitate the identification of the air-snow interface, even when it is only intermittently retrieved across individual pixels.

The snow-depth estimates derived from the mean profiles exhibit absolute errors below $5$~cm at Snowpits~2 and 3. At Snowpit~1, where the air-snow interface is not retrieved in the mean profile, the snow depth is underestimated by approximately $15$~cm.

%% file: 7_DiscussionAndConclusion.tex
\section{Discussion and conclusions}
\label{sec:discussion}

This study introduced and experimentally validated a physically motivated layered-interface model for SAR tomographic imaging of seasonal snow. Unlike conventional tomographic imaging techniques, the proposed approach explicitly accounts for the layered structure of the snowpack, representing its radar response through a limited number of spatially distributed scattering interfaces locally parallel to the terrain. This representation is motivated by previous high-resolution ground-based experiments showing that significant radar contributions can originate from electromagnetic contrasts between adjacent snow layers \citep{tebaldini_high_2013,rekioua_permittivity_2017,frey_tomographic_2018}. Incorporating this physical prior into a sparse inversion framework enables super-resolution tomographic reconstruction despite the limited bandwidth and tomographic aperture.

The experimental results demonstrate the ability of the proposed approach to reconstruct the internal stratigraphy of the snowpack using a bandwidth of only $400$~MHz. Several reconstructed interfaces show close agreement with the morphological transitions identified in the snowpits and remain spatially consistent over neighbouring pixels. At Snowpit~3, the independent SNOWAVE measurements further support the physical interpretation of the reconstructed interfaces, including those associated with changes in dielectric permittivity rather than distinct morphological transitions. These findings indicate that the proposed approach is sensitive to both morphological and dielectric discontinuities within the snowpack, although the specific physical properties responsible for each scattering contribution cannot always be identified.

Not all the observed snowpack transitions were successfully reconstructed. Some interfaces identified by SNOWAVE and snowpit measurements do not produce distinct contributions in the tomographic reconstruction. This may result from weak dielectric contrasts, gradual variations in snow properties, or insufficient resolution to separate closely spaced interfaces. The influence of the acquisition geometry is also evident in far range, where the coarser nominal vertical resolution is associated with a reduced number of reconstructed interfaces.

Furthermore, consistently with previous experimental findings, the weak radar response from the air-snow interface under dry-snow conditions limits its detection at individual pixels, resulting in a systematic underestimation of snow depth when this interface is not retrieved. Nevertheless, spatial averaging of the reconstructed tomographic profiles facilitates the identification of weak but spatially persistent scattering contributions. Snow-depth estimates derived from the mean profiles exhibit absolute errors below $5$~cm at Snowpits~2 and 3, and approximately $15$~cm at Snowpit~1, where the air-snow interface was not detected.

Further validation under different snow conditions and acquisition geometries is needed to assess the robustness of the proposed model. More extensive snowpit measurements and multi-frequency radar observations would also help establish the relationship between the reconstructed scattering interfaces and specific physical properties of the snowpack.

Overall, the results demonstrate that exploiting the physical structure of the snowpack in the tomographic inversion enables the reconstruction of internal interfaces using substantially narrower bandwidths than those employed in previous ground-based experiments. The use of a bandwidth compatible with airborne and spaceborne SAR systems represents an important step towards extending three-dimensional snowpack imaging to larger spatial scales.